\documentclass[10pt,conference]{IEEEtran}
\IEEEoverridecommandlockouts

\usepackage{graphicx}
\usepackage{algorithm}
\usepackage{algpseudocode}
\usepackage{soul}
\usepackage{amsmath}
\usepackage[skip=0pt]{caption}
\usepackage{subcaption}
\usepackage{rotating}
\usepackage{xspace}
\usepackage{color, colortbl}
\usepackage{xcolor}
\usepackage[frozencache]{minted}
\usepackage{multirow}
\usepackage[many]{tcolorbox}
\usepackage{enumitem}
\usepackage{ulem}
\usepackage{booktabs}
\usepackage{makecell}
\usepackage[hyphens]{url}
\usepackage{framed}

\newcommand{\tool}{\textsc{atlas}\xspace}
\newcommand{\ttsmall}[1]{\texttt{\small #1}}

\newminted[mintedjava]{java}{
  frame=lines,
  framesep=1mm,
  baselinestretch=1,
  fontsize=\scriptsize,
  breaklines,
  breakanywhere,
  linenos,
  numbersep=4pt,
  style=xcode
}
\newcounter{findingctr}
\newtcolorbox{finding}{%
  colback=blue!5,        % Light background
  colframe=blue!50!black,% Border color
  boxrule=0.4pt,         % Thin border
  arc=0.8mm,             % Rounded corners
left=0pt, right = 0pt, top=0pt, bottom=0pt,
  before upper={\stepcounter{findingctr}Finding~\thefindingctr:~}, % Auto-label
}

\definecolor{shadecolor}{RGB}{220,230,250}

\newenvironment{findingbox}[1]{%
  \vspace{-2pt}
  \begin{shaded}
  \noindent\textbf{Finding #1:}\ %
}{%
  \end{shaded}
  \vspace{-2pt}
}

\newcommand{\vgroup}[1]{%
  \rotatebox[origin=c]{90}{#1}%
}

\AtBeginDocument{%
  }

\begin{document}

% \title{Co-Aster: Creating Self-Contained API Tests}
% \title{Retrofitting API Tests for Data Independence via Synthesized APIs}
% \title{An Empirical Study to Evaluate How Data Independence Can be Achieved in API Testing and Can LLM Help}
% \title{State Independence in API Testing: Patterns, Empirical Evidence, and the Role of Large Language Models}
\title{State Independence in Web API Testing: Patterns and Implications for LLM-Based Test Generation}

% \author{Rangeet Pan}
% \email{rangeet.pan@ibm.com}

% \affiliation{%
%   \institution{IBM Research}
%   \city{Yorktown Heights}
%   \state{NY}

% \author{Ruikai Huang}
% \email{rkh@gatech.edu}
% \affiliation{%
%   \institution{Georgia Institute of Technology}
%   \city{Atlanta}
%   \state{GA}

% \author{Rahul Krishna}
% \email{rkrsn@ibm.com}

% \affiliation{%
%   \institution{IBM Research}
%   \city{Yorktown Heights}
%   \state{NY}

% \author{Raju Pavuluri}
% \email{pavuluri@us.ibm.com}

% \affiliation{%
%   \institution{IBM Research}
%   \city{Yorktown Heights}
%   \state{NY}

% \author{Alessandro Orso}
% \email{alessandro.orso@cc.gatech.edu}
% \affiliation{%
%   \institution{University of Georgia}
%   \city{Athens}
%   \state{GA}

% \author{Saurabh Sinha}
% \email{sinhas@us.ibm.com}
% \affiliation{%
%   \institution{IBM Research}
%   \city{Yorktown Heights}
%   \state{NY}

\makeatletter
\newcommand{\linebreakand}{%
  \end{@IEEEauthorhalign}
  \hfill\mbox{}\par
  \mbox{}\hfill\begin{@IEEEauthorhalign}
}
\makeatother

\author{\IEEEauthorblockN{Ruikai Huang}
\IEEEauthorblockA{
\textit{Georgia Institute of Technology}\\
Atlanta, Georgia, USA \\
rkh@gatech.edu}
\and
\IEEEauthorblockN{Saurabh Sinha}
\IEEEauthorblockA{
\textit{IBM Research}\\
Yorktown Heights, New York, USA \\
sinhas@us.ibm.com}
\and
\IEEEauthorblockN{Rangeet Pan}
\IEEEauthorblockA{
\textit{IBM Research}\\
Yorktown Heights, New York, USA \\
rangeet.pan@ibm.com}
\linebreakand
\IEEEauthorblockN{Tyler Stennett}
\IEEEauthorblockA{
\textit{Georgia Institute of Technology}\\
Atlanta, Georgia, USA \\
tyler.stennett@gatech.edu}
\and
\IEEEauthorblockN{Alessandro Orso}
\IEEEauthorblockA{
\textit{University of Georgia}\\
Athens, Georgia, USA \\
orso@uga.edu}
}

% \renewcommand{\shortauthors}{Pan et al.}

% \author{\IEEEauthorblockN{Anonymous Author(s)}
% }

\maketitle
\begin{abstract}

State-independent integration tests do not rely on persistent state left by prior executions, other tests, or external processes, which makes them more reliable, reproducible, and maintainable. Although managing persistent state is especially important for API integration tests, little is known about how developers achieve state independence in practice.
We present an empirical study of persistent state management in API-level integration tests across 62 open-source web API applications from GitHub. To enable the study, we develop \tool, an LLM-assisted, human-in-the-loop framework that identifies API integration tests, assesses their state independence, and classifies the patterns used to manage persistent test data. On a manually verified dataset, \tool achieves 99.7\% accuracy in identifying integration tests and 92--99.7\% accuracy across state-management labels.
% Using the resulting labels, we quantify the prevalence of API-level integration tests, assess their degree of state independence, and characterize the data setup and cleanup patterns developers employ to achieve state independence. We further generate API test suites for 50 applications using a state-of-the-art coding agent and compare its state-management strategies with those observed in developer-written tests.
% Our study finds that 47.4\% of agent-generated tests use mocking or stubbing to establish state, while 87.1\% require no cleanup; explicit setup is commonly placed in fixture methods, and cleanup, when present, is largely centralized.
% These findings reveal that, compared with developer-written tests, the agent adopts a narrower and more mock-centric strategy, suggesting that coding agents can achieve strong isolation but may underexercise real service--persistence interactions unless generation objectives explicitly balance state independence with integration depth.
Our results show that API integration tests are widespread: 42.5\% of API tests exercise both the service and persistence layers, and 90\% of applications contain such tests. Of these tests, 99\% are fully state independent, typically through minimal state manipulation, test-local data setup, and centralized cleanup.
In contrast, a state-of-the-art coding agent adopts a narrower, mock-centric strategy: 47.2\% of its generated tests establish state through mocking or stubbing, and 80.7\% require no cleanup. The generated tests also reach about half the line coverage of developer-written tests and exercise far less persistence code.
These findings suggest that coding agents achieve strong isolation but may underexercise real service--persistence interactions unless generation objectives explicitly balance state independence with integration depth.
Our work provides the first large-scale characterization of persistent state management in web API integration tests, offers insights for generating reliable, independently executable tests with coding agents, and demonstrates an extensible human-in-the-loop LLM methodology for studying complex software engineering practices at scale.

\end{abstract}

\section{Introduction}
\label{sec:introduction}

Web API tests frequently exercise functionality that spans multiple layers of an application. 
% A single test may dispatch an HTTP request through a controller and service layer, read or modify persistent data, and then validate the resulting response. 
An API integration test sends a request to the controller layer, activates multiple components and layers of the application (e.g., service layer and business logic layer), exercises or intends to exercise the persistence layer, and then validates the resulting response.
Such tests provide valuable assurance about cross-layer interactions that cannot be captured by isolated unit tests. However, their dependence on persistent application state also creates an important reliability challenge: a test may assume that specific data already exists, depend on state established by an earlier test, or leave persistent changes that impact subsequent executions.

With regard to persistent state, we define a test as (1) (fully) \textit{state-independent} if it establishes all persistent state required for its execution and removes any state it creates or modifies afterward; (2) 
partially state-independent if it establishes the required state but omits the necessary cleanup, and (3) state-dependent if it does not establish the required state, but assumes one before execution.
Persistent state independence improves repeatability by enabling tests to execute correctly in isolation, in arbitrary orders, and across different environments. In contrast, state-dependent tests may pass only after another test has executed or when the database has been initialized through external configuration. Such hidden dependencies complicate failure diagnosis because developers must reason about prior executions and implicit environmental assumptions. They can also limit unordered test execution and reduce the effectiveness of techniques such as regression test selection, test prioritization, and test suite reduction, all of which assume that tests can be executed independently.

Despite its importance, persistent state independence in API-level integration tests has received little empirical attention. In particular, it remains unclear how frequently API tests exercise the persistence layer, achieve state independence, and manage persistent test data through setup and cleanup mechanisms. 
% This gap is increasingly important with the emergence of repository-level coding agents. Modern coding agents can inspect an application, discover its API surface, generate tests, execute them, and iteratively repair failures. Although these agents may produce test suites that compile and pass, a successful execution does not necessarily imply that the tests are independent of pre-existing state or of one another. Coding agents may rely on scoped mocks, directly manipulate repositories, centralize cleanup in fixtures, or overlook hidden dependencies that appear only under reordered or repeated execution. Understanding the state-management practices adopted by such agents is therefore important for evaluating and improving LLM-based test generation.
This gap has become increasingly important with the emergence of repository-level coding agents, which can inspect an application, generate API tests, execute them, and iteratively repair failures. 
However, agent-generated tests that compile and pass need not be state-independent, and they may not implement state independence properly.
% they may rely on pre-existing database state, manipulate persistence directly rather than through the application’s API, or contain hidden inter-test dependencies through shared state or fixtures. 
Understanding how coding agents manage persistent state is therefore essential for evaluating the quality of agent-generated API tests and improving automated test generation.

In this paper, we present an empirical study of persistent state independence in web API testing. Our study examines 62 open-source Java web API applications organized into two disjoint datasets: a manually validated dataset of 12 applications and a larger dataset of 50 applications mined from GitHub. We analyze both developer-written test suites and test suites generated by a state-of-the-art coding agent, and investigate the following research questions:

\begin{itemize}[leftmargin=*]
    \item \textbf{RQ1:} (Prevalence of API integration tests) How common are API-level integration tests that exercise the service and persistence layers?
    \item \textbf{RQ2:} (Prevalence of state independence) How common are fully or partially state-independent API-level integration tests?
    \item \textbf{RQ3:} (State-independence patterns) What patterns do developers use to create state-independent API-level tests?
    \item \textbf{RQ4:} (State independence in agent-generated tests) How do the state-independence patterns of agent-generated API-level tests compare with those of developer-written tests?
    \item \textbf{RQ5:} (Quality of agent-generated tests) How do state-independence patterns affect the quality of agent-generated tests?
    % \item \textbf{RQ5:} (Retrofitting tests for state independence) \hl{optional RQ} How effective is \tool in retrofitting existing tests to make them state independent?    
    % \item \textbf{RQ6:} (State independence in retrofitted tests) \hl{optional RQ} What are the patterns of state independence in the retrofitted tests?
\end{itemize}

Conducting this study at scale requires reasoning about behavior that cannot be inferred reliably from syntax alone. Data loading and cleanup may occur directly within a test method, in setup or teardown fixtures, through class or method annotations, in inherited methods, or within application-specific helper methods. Moreover, operations that create or delete persistent data may be part of the behavior under test rather than test setup or cleanup. Determining whether a test is state independent therefore requires interpreting the role of these operations in the context of the test. To support this analysis, we develop \tool, a human-in-the-loop, LLM-assisted labeling approach for identifying and characterizing persistent-state independence in API tests. \tool first applies static analysis to identify candidate API test methods and recover the relevant code context, including enclosing classes, fixtures, annotations, and reachable helper methods. Two independent LLM-based labelers then analyze each test using a structured output schema and a taxonomy of persistent data manipulation patterns.
When their labels disagree, a third LLM adjudicates the conflict using the same code context, the proposed labels, and their rationales. 
Previously adjudicated examples are retrieved to improve labeling consistency, while candidate behaviors that do not fit into the existing taxonomy are surfaced for manual review. Newly identified patterns are incorporated into the taxonomy, and the labeling process is repeated as the taxonomy evolves.

% \hl{Summarize main results and implications for improving agent-driven test generation}

This iterative expansion resulted in 10 patterns for data-manipulation mechanism in the final taxonomy.
With this taxonomy, we evaluate \tool on the manually verified validation dataset. It achieves 99.7\% accuracy in distinguishing API integration tests from other API tests. Its accuracy ranges from 92\% to 99.7\% across the data-loading and cleanup labels, supporting its use for analyzing the substantially larger full dataset.

Our results show that state independence is broadly relevant to real-world API testing. In the full dataset, 42.5\% of API tests exercise both the service and persistence layers, and 90\% of the applications contain at least one such test. Developers make 99\% of these integration tests fully state independent, typically by avoiding unnecessary state manipulation, preparing test-specific data in test methods or fixtures, and centralizing reusable cleanup in fixtures. The resulting load-to-cleanup flows are often asymmetric: a test may require initial data without requiring cleanup, or may require cleanup for state created by the operation under test without depending on a particular initial state. 

% Our results show that persistent-state independence is relevant to a substantial proportion of API tests. In the 50-application full dataset, 42.5\% of API tests are classified as persistence-layer integration tests, and 90\% of applications contain at least one such test. Of these integration tests, 99\% are classified as fully state independent. Developers employ diverse state-management strategies, with setup often tailored to individual tests and cleanup centralized or unnecessary, resulting in asymmetric load-to-cleanup patterns.

The evaluated coding agent adopts a narrower strategy: 47.2\% of its analyzed tests use mocking or stubbing for setup, and 80.7\% require no cleanup. Across 30 runnable applications, its generated suites achieve 7.74\% pooled line coverage, compared with 16.46\% for developer-written suites, and exercise substantially less persistence-related code. A revised prompt discouraging unnecessary mocking and explicitly targeting real persistence increases line coverage to 9.62\%, with improvements in method and persistence-related coverage as well. These findings suggest that generators should treat state independence and integration depth as distinct objectives, reason separately about preconditions and side effects, and explicitly preserve the intended persistence interactions during generation.

The main contributions of this paper are:
\begin{itemize}
\item A large-scale empirical study of persistent-state independence in API-level integration tests across 62 open-source Java web API applications.
\item \tool, a human-in-the-loop, LLM-assisted labeling approach that combines static analysis, independent LLM labeling, adjudication, retrieval of previously labeled examples, and iterative taxonomy expansion.
\item A taxonomy and empirical analysis of the locations, mechanisms, and load-to-cleanup flows developers use to create state-independent API tests.
\item An empirical investigation of state independence in test suites generated by a state-of-the-art coding agent, together with implications for the design and evaluation of LLM-based test-generation systems.
\item An open-source artifact containing \tool, the datasets, and the empirical results, enabling replication of our study and supporting future research on persistent state management in API testing~\cite{artifact}.
\end{itemize}

% The remainder of the paper is organized as follows. Section~\ref{sec:dataset} describes the datasets and the \tool labeling approach, and Section~\ref{sec:experiment} presents the experimental setup. Sections~\ref{sec:rqs} answers the five research questions. Section~\ref{sec:related} discusses related work, Section~\ref{sec:threat} presents threats to validity, and Section~\ref{sec:conclusion} concludes.
% \input{motivation}
% \input{available_crud}
% \input{approach}
% \input{dataset}
% \input{rqs}
% \input{discussion}
\begin{figure*}[t]
    \centering
    \includegraphics[width=.8\linewidth]{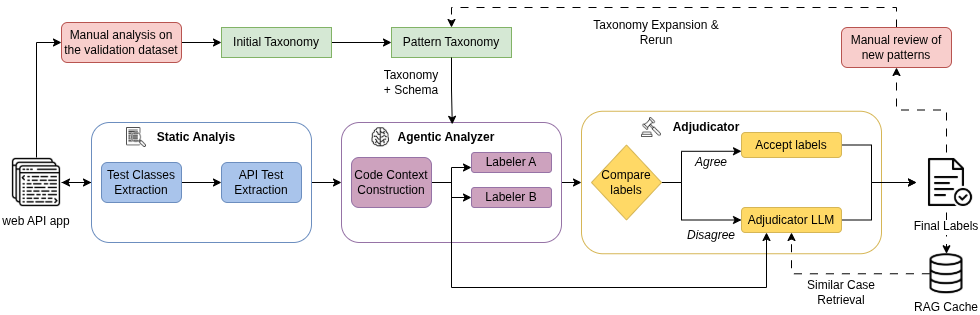}
    \vspace{-8pt}
    \caption{Overview of the \tool approach.}
    \vspace{-15pt}
    \label{fig:overview}
\end{figure*}

\section{Data Collection and Labeling Approach}
\label{sec:dataset}

\begin{table}[t]
  \centering
  \scriptsize
  \caption{Validation dataset and full dataset.}
  \resizebox{\linewidth}{!}{
  \begin{tabular}{clrrrcc}
    \toprule
    & Application & API Endpoints & Files & NCLOC & Test Classes & Test Methods \\
    \midrule

    \multirow[c]{9}{*}{\vgroup{EMB}}
      & catwatch            & 23   & 102  & 6,644   & 39  & 73  \\
      & cwa-verification    & 5    & 58   & 3,544   & 11  & 76  \\
      & features-service    & 18   & 33   & 1,492   & 10  & 34  \\
      & genome-nexus        & 23   & 405  & 22,526  & 67  & 138 \\
      & gestaohospital      & 20   & 39   & 2,496   & 6   & 24  \\
      & languagetool        & 2    & 1,385& 113,277 & 593 & 943 \\
      & market              & 13   & 124  & 7,787   & 19  & 92  \\
      & ocvn                & 258  & 515  & 28,093  & 65  & 143 \\
      & proxyprint          & 115  & 73   & 6,037   & 5   & 13  \\
    \midrule

    \multirow[c]{3}{*}{\vgroup{GitHub}}
      & ofbiz              & 3,249 & 1,194 & 259,174 & 88 & 288 \\
      & petclinic          & 17    & 40    & 1,925   & 21 & 56  \\
      & shopizer           & 306   & 1,202 & 75,366  & 37 & 55  \\
    \midrule

      & \textbf{Validation Total}
      & \textbf{4,049}
      & \textbf{5,170}
      & \textbf{528,361}
      & \textbf{961}
      & \textbf{1,935} \\
    \midrule

      & \textbf{Full Dataset}
      & \textbf{5,017}
      & \textbf{26,107}
      & \textbf{1,998,102}
      & \textbf{15,169}
      & \textbf{26,566} \\
    \bottomrule
  \end{tabular}
  }
  \label{tb:dataset}
\end{table}

In this study, we collected 62 web API applications organized into two disjoint datasets: (1) a validation dataset of 12 applications and (2) a full dataset of 50 applications.

The validation dataset served two purposes: bootstrapping the initial taxonomy of state independence patterns, which was iteratively expanded using the full dataset, and evaluating the accuracy of the final labeling approach. As shown in Table~\ref{tb:dataset}, it comprises 12 applications with 4,049 API endpoints, 5,170 source files, 528,361 lines of source code, 961 test classes, and 1,935 test methods. Nine applications were selected from the EvoMaster Benchmark (EMB)~\cite{EMB}, a widely used collection of open-source web services for evaluating API testing tools. To increase application diversity and reduce the risk of overfitting to EMB, we included three additional applications sampled from the Hamster dataset~\cite{pan2026hamster}: Apache OFBiz (ofbiz), Shopizer, and Spring PetClinic (petclinic).

The full dataset was constructed from the Hamster dataset~\cite{pan2026hamster}, which contains over 2,600 open-source Java projects. We first filtered the projects identified by Hamster as containing API-level tests and, given the high computational cost of our analysis, randomly sampled 50 applications containing no more than 200 API tests. As shown in Table~\ref{tb:dataset}, the resulting dataset comprises 5,017 API endpoints, 26,107 source files, 1,998,102 lines of source code, 15,169 test classes, and 26,566 test methods. We applied \tool to this dataset to investigate how developers implement state independence in API-level integration tests in practice.

Figure~\ref{fig:overview} presents an overview of \tool, which consists of three components: (1) a static analysis stage that identifies API test classes and methods and recovers the required code context; (2) an agentic analysis stage in which two independent LLMs classify and label each API test using the current pattern taxonomy; and (3) an adjudication stage that compares the two analyses, invokes a third LLM to resolve disagreements, and proposes previously unseen patterns for manual review and addition to the taxonomy.

\subsection{Static Analysis}
This component analyzes the source code of a web API application to identify the population of tests to be labeled. It uses CLDK~\cite{cldk}, a multi-language program-analysis library that extracts structured program facts, including project structure, class metadata, imports, annotations, inheritance relationships, and method bodies.
First, we use CLDK to identify test classes located under the \ttsmall{src/test} directory of each application submodule. To exclude non-API tests, we apply a heuristic filter based on imported packages. Specifically, \tool recognizes test classes that use one or more of eight widely used API-testing frameworks: Spring Test~\cite{spring_test}, REST Assured~\cite{rest_assured}, Mockito~\cite{mockito}, Cucumber~\cite{cucumber}, PowerMock~\cite{powermock}, MockMvc~\cite{mockmvc}, jMock~\cite{jmock}, and WebTestClient~\cite{webtestclient}.
% Note that this is a heuristic-based preliminary filter. It does not guarantee the recognized classes are API-level tests. Neither does it indicate the class is an integration test class. The following agentic steps will further determine if the class is truely an API-level test class or integration test class.
This preliminary filter is heuristics-based; the subsequent LLM-based analysis determines whether a candidate is indeed an API-level integration test.
From the identified test classes, we extract test methods annotated with JUnit’s \ttsmall{@Test}. We discard methods with empty or comment-only bodies, as these typically represent placeholders or unimplemented tests.
% The extracted test classes, along with their associated test methods, are fed into the angentic analyzer for pattern categorization.
Each remaining test method is then emitted as a labeling unit, identified by its fully qualified class name and method signature, for analysis by the downstream LLM-based components.

\subsection{Agentic Analyzer}
In this stage, two independent LLM-based labelers analyze and classify each labeling unit according to the pattern used to achieve state independence.
For each unit, \tool resolves the method identifier into a code document containing the target test method together with its statically recoverable context, including the enclosing test class, visible setup and teardown methods, and helper methods reachable from the test. Helper methods are non-test methods defined in test classes and invoked by test methods.
% This context is important because data loading and cleanup behavior may not be located directly inside the test method or even the test class; it may appear in test fixtures (i.e., setup and teardown methods), helper calls, annotations, or inherited setup and teardown logic. The analyzer therefore presents the LLMs with a bounded but context-rich view of the test, rather than asking them to classify an isolated method body.
Computing this context is essential because data setup and cleanup logic may reside outside the test method—or even the test class—in fixtures, helper methods, annotations, or inherited setup and teardown logic. Rather than classifying an isolated method body, each LLM receives a bounded, context-rich view of the test.

The analyzer next invokes two independent LLM-based labelers on the resolved code document. Both labelers receive the same taxonomy of known data-manipulation patterns and structured output schema but produce their judgments independently.
Each labeler determines whether the test is an integration test, identifies the locations of any data setup or cleanup logic, selects the primary mechanism used, and records whether the behavior is required for test execution.
To avoid misclassification, the labelers are instructed to distinguish test setup and cleanup from the behavior under test, ensuring that API calls are not labeled as data manipulation solely because they create, modify, or delete persistent state.
In addition to structured labels, each labeler provides a textual rationale explaining its decisions; this makes the analysis auditable and enables the downstream adjudicator to identify and resolve disagreements.

% The agentic analyzer also maintains a cache for retrieval-augmented generation. After each test receives a   When retrieved examples are available, the analyzer may provide a small number of similar prior cases as reference material; however, these examples are used only to calibrate the decision and not to infer facts that are absent from the current test code. This design encourages conservative labeling based on explicit code evidence while still allowing the system to benefit from prior labeled examples.

Because the LLM-based labelers rely on a taxonomy of data-manipulation patterns, we first manually analyzed the 12 applications in the validation dataset to create an initial set of state-independence patterns.
% This initial taxonomy contains 4 categories of data manipulation location, including test fixture method, test method, test annotation and not present, and 5 categories of data manipulation mechanism, including framework annotation, persistence framework API, database JDBC API, REST/HTTP API and not present.
The initial taxonomy defines four categories of data-manipulation location (test fixture method, test method, test annotation, and not present) and five categories of data-manipulation mechanism (framework annotation, persistence framework API, JDBC API, REST/HTTP API, and not present).
% However, the taxonomy is intentionally extensible: when \tool encounters behavior that does not fit the existing categories, it can flag it as a potential new pattern and suggest a new category. These new patterns will subsequently be presented to the adjudicator, which will analyze the test again. Should the adjudicator still determines them as new patterns, these unseen patterns will be marked for manual review for taxonomy expansion.
The taxonomy is intentionally extensible. When \tool encounters behavior that does not fit an existing category, it flags the behavior as a candidate new pattern and invokes the adjudicator for a second analysis. If the adjudicator likewise determines that the behavior falls outside the current taxonomy, the pattern is marked for manual review and incorporated into the taxonomy after validation.
% These suggested patterns are then manually reviewed to determine whether they represent meaningful recurring behavior that should be incorporated into the taxonomy. Starting with this initial taxonomy of patterns, we performed iterations of labeling on the full dataset. Since we attempt to expand the taxonomy to better cover the more diverse behaviors in the full dataset, every time the taxonomy is expanded with manually reviewed new patterns, we will run a new iteration of labeling. With this automated approximation with human-in-the-loop, we eventually derived 6 more patterns for data manipulation mechanism. With these additional patterns in the taxonomy, the labelers are capable to categorize \hl{X\%} of the tests in the full dataset while demonstrates a high accuracy~\hl{X\%} of labeling on the validation dataset.

\subsection{Adjudicator} 
% The third component adjudicates the outputs of the two labelers. When the labelers agree on the relevant decision fields, their classification can be accepted directly. When they disagree, an adjudicator LLM reviews the same test context together with both labelers’ outputs and produces a final resolved label. This adjudication stage is also responsible for identifying cases that do not fit the known pattern taxonomy. Such cases are surfaced as candidate new patterns for manual review, allowing the taxonomy to evolve as the system encounters recurring forms of data loading, cleanup, or execution behavior that are not well captured by the existing labels.
% The adjudicator is used when the two independent labelers disagree on the core classification labels (excluding the textual rationales). Rather than accepting one labeler by default, the adjudicator compares their outputs and invokes a third LLM to resolve the conflict. The adjudicator receives the same code context as the labelers, together with both labelers’ structured outputs and rationales. This allows it to inspect the disputed fields directly and determine which interpretation is better supported by the visible test code.
The adjudicator is invoked whenever the two independent labelers disagree on one or more classification labels (excluding textual rationales). Rather than accepting one judgment by default, it compares the competing analyses and invokes a third LLM to resolve the disagreement. The adjudicator receives the same code context as the labelers, together with their structured outputs and rationales, enabling it to inspect the conflicting fields and determine which interpretation is best supported by the available evidence.
% The adjudicator follows the same taxonomy and schema as the labelers, but its role is different. The labelers independently classify the test, while the adjudicator performs a comparative review of their decisions. For example, one labeler may classify a repository call as data loading, while the other may treat the same call as part of the behavior under test. The adjudicator must then decide whether the call prepares the persistent state required by the test or whether it is the action being verified. Similarly, it resolves disagreements about whether cleanup occurs in a fixture or test method, whether a mechanism should be categorized as persistence, JDBC, REST/HTTP, mocking, or another pattern, whether the test appears to require deployed services, etc.
Although the adjudicator uses the same taxonomy and output schema as the labelers, its role is fundamentally different. Whereas the labelers classify tests independently, the adjudicator compares and reconciles their decisions. For example, one labeler may classify a repository call as data setup, while the other interprets it as part of the behavior under test. The adjudicator must determine whether the call establishes the persistent state required for the test or constitutes the behavior being verified. It similarly resolves disagreements about the location of data setup or cleanup, the mechanism used, and other classification decisions.

% The adjudicator component also maintains a cache for retrieval-augmented generation~(RAG). After each test receives its final labels from the adjudicator, its method definition is embedded into a FAISS vector index~\cite{faiss} and its full labels are stored in a database. When a later test is analyzed, the adjudicator retrieves the most similar prior tests and their final labels as reference examples.
% The adjudicator also uses retrieved examples when available. These examples consist of similar previously labeled tests and their final labels, retrieved through the program’s RAG mechanism. 
% They are used as reference cases to improve consistency across the dataset, but the adjudicator is instructed not to infer facts from examples that are not present in the current test. In this way, RAG supports consistency without replacing code-grounded analysis.

The adjudicator maintains a retrieval-augmented generation (RAG) cache~\cite{faiss}. After a test receives its final labels, its method definition is embedded into a FAISS vector index and the labels are stored in a database. During adjudication, the most similar previously labeled tests and their final labels are retrieved as reference examples. These examples improve labeling consistency across the dataset, but the adjudicator is explicitly instructed not to infer facts unsupported by the current test. Thus, RAG promotes consistency without replacing code-grounded analysis.
% Finally, the adjudicator contributes to the taxonomy expansion. If neither labeler’s interpretation fits the existing taxonomy well, or if both labelers identify behavior that falls outside the known categories, the adjudicator can preserve that uncertainty by marking the case as not fitting an existing pattern and surfacing it for manual review. These cases are important because they reveal limitations in the current taxonomy. During manual review, humans examine such suggested patterns and decide whether they represent isolated edge cases or meaningful recurring behaviors of data manipulation that should be incorporated into the taxonomy.
% These suggested patterns are then manually reviewed to determine whether they represent meaningful recurring behavior that should be incorporated into the taxonomy. 
The adjudicator also supports taxonomy expansion. If neither labeler’s interpretation fits the current taxonomy, or if both identify behavior that falls outside the known categories, the adjudicator marks the test for manual review. Reviewers then determine whether the behavior represents an isolated edge case or a recurring data-manipulation pattern that warrants a new taxonomy category.

% Starting with this initial taxonomy of patterns, we performed iterations of labeling on the full dataset. Since we aim to expand the taxonomy to better cover the more diverse behaviors in the full dataset, every time the taxonomy is expanded with new patterns through manual review, we will run a new iteration of labeling. With this automated approach with human in the loop, we eventually discovered 6 more patterns for data manipulation mechanism. Incorporating these additional patterns into the taxonomy, the labelers are capable to categorize over 99\% of the tests in the full dataset while demonstrating over 90\% accuracy of labeling on the validation dataset. The final taxonomy of state independence patterns is discussed in \S\ref{sec:rq3}.
Starting from the initial taxonomy, we iteratively labeled the full dataset. After each round of manual review, newly identified patterns were incorporated into the taxonomy and the dataset was relabeled. Through this human-in-the-loop process, we discovered five additional data-manipulation mechanisms. The resulting taxonomy enables the labelers to classify more than 99\% of the tests in the full dataset while achieving over 90\% labeling accuracy on the validation dataset. \S\ref{sec:rq3} presents the final taxonomy of state-independence patterns.

% \input{tables/dataset}

% \noindent\textbf{\textit{Experiment Setup}}
\section{Experiment Setup}
\label{sec:experiment}

\noindent \textit{LLMs.} We assign different models to different components. The agentic analyzer is configured with relatively cost-efficient models: Labeler A uses Gemini 2.5 Flash-Lite, a lightweight and fast model, while Labeler B uses GPT-4o, which provides a stronger independent judgment while remaining practical for batch processing. The adjudicator uses Claude Sonnet 4.5, a more capable reasoning-oriented model for its more difficult or ambiguous tasks.
The RAG embedding model is configured as OpenAI Text Embedding 3 (small).

\noindent \textit{Metrics.} We use accuracy as the evaluation metric for labeling. Due to the large scale of the full dataset, we evaluated \tool with the full pattern taxonomy on the relatively smaller validation dataset. We manually verified labels for each test for correctness. For each individual kind of label, the percentage of correct ones among the total count is the accuracy number.

\noindent \textit{Coding Agents.} To generate API-level tests for the full dataset, we used Claude Code with its native subagent workflow, configured to use Sonnet 4.6 with the high-effort setting.

\section{Empirical Study}
\label{sec:rqs}
\begin{table}[t]
    \centering
    \scriptsize
    \caption{Prevalence of API integration tests in the validation dataset.}
\resizebox{.9\linewidth}{!}{
\begin{tabular}{lrrrrr}
\toprule
Application &
\makecell{Test\\Classes} &
\makecell{Test\\Methods} &
\makecell{API\\Tests} &
\makecell{Integration\\Tests} &
\makecell{Integration/\\API} \\
\midrule
catwatch                & 39  & 73  & 57  & 41 & 71.9\% \\
cwa-verification & 11  & 76  & 67  & 67 & 100.0\% \\
features-service        & 10  & 34  & 22  & 22  & 100.0\% \\
gestaohospital          & 6   & 24  & 22  & 22  & 100.0\% \\
proxyprint              & 5   & 13  & 8   & 8  & 100.0\% \\
languagetool            & 593 & 943 & 5   & 0  & 0.0\% \\
market                  & 19  & 92  & 92  & 49 & 53.3\% \\
ocvn                    & 65  & 143 & 126 & 111 & 88.1\% \\
genome-nexus            & 67  & 138 & 114 & 24 & 21.1\% \\
ofbiz                   & 88  & 288 & 65  & 0  & 0.0\% \\
petclinic               & 21  & 56  & 53  & 46 & 86.8\% \\
shopizer                & 37  & 55  & 55 & 46 & 83.6\% \\
\midrule
% \hline
\textbf{Total} & 961 & 1,935 & 686 & 436 & 63.6\% \\
\bottomrule
\end{tabular}
}
\label{tb:integration}
\end{table}

\subsection{Prevalence of API-level integration tests}
\label{sec:rq1}

\begin{table}[t]
    \centering
    \scriptsize
    \caption{Prevalence of API integration tests (full dataset).}
\resizebox{1\linewidth}{!}{%
\begin{tabular}{>{\raggedright\arraybackslash}lrrrrr}
\toprule
Application &
\makecell{Test\\Classes} &
\makecell{Test\\Methods} &
\makecell{API\\Tests} &
\makecell{Integration\\Tests} &
\makecell{Integration/\\API} \\
\midrule
all-things-cqrs & 4 & 5 & 3 & 3 & 100.0\% \\
asciidoctorj & 141 & 429 & 1 & 1 & 100.0\% \\
ballcat & 173 & 285 & 88 & 42 & 47.7\% \\
blueocean-plugin & 239 & 619 & 176 & 102 & 58.0\% \\
chaos-monkey-spring-boot & 82 & 162 & 134 & 72 & 53.7\% \\
COLA & 133 & 143 & 66 & 66 & 100.0\% \\
database-rider & 232 & 560 & 40 & 40 & 100.0\% \\
dubbo-samples & 148 & 367 & 60 & 58 & 96.7\% \\
eventeum & 83 & 176 & 163 & 91 & 55.8\% \\
% \makecell[l]{eventuate-tram-examples-\\\hspace*{1em}customers-and-orders} & 9 & 7 & 7 & 7 & 100.0\% \\
eventuate-tram-examples & 9 & 7 & 7 & 7 & 100.0\% \\
% \makecell[l]{eventuate-tram-sagas-examples-\\\hspace*{1em}customers-and-orders} & 3 & 4 & 4 & 2 & 50.0\% \\
eventuate-tram-sagas-examples & 3 & 4 & 4 & 2 & 50.0\% \\
excel-spring-boot-starter & 18 & 6 & 4 & 4 & 100.0\% \\
fastjson2 & 8,076 & 9,294 & 15 & 13 & 86.7\% \\
getting-started-guides & 1 & 1 & 1 & 1 & 100.0\% \\
gitblit & 104 & 692 & 127 & 0 & 0.0\% \\
gitlab-plugin & 66 & 216 & 104 & 80 & 76.9\% \\
gs-rest-service & 2 & 2 & 2 & 2 & 100.0\% \\
hsweb-framework & 129 & 299 & 107 & 103 & 96.3\% \\
iri & 90 & 337 & 169 & 5 & 3.0\% \\
jhipster-lite & 441 & 1,017 & 157 & 22 & 14.0\% \\
jifa & 46 & 154 & 15 & 13 & 86.7\% \\
kayenta & 66 & 153 & 93 & 19 & 20.4\% \\
keycloak-quickstarts & 23 & 39 & 9 & 9 & 100.0\% \\
mapstruct-examples & 21 & 35 & 1 & 1 & 100.0\% \\
MyShopPlus & 7 & 11 & 10 & 10 & 100.0\% \\
nanohttpd & 55 & 192 & 13 & 0 & 0.0\% \\
parquet-java & 474 & 1,864 & 192 & 0 & 0.0\% \\
problem-spring-web & 126 & 181 & 95 & 63 & 66.3\% \\
ratpack & 36 & 14 & 9 & 9 & 100.0\% \\
redisson & 442 & 2,886 & 5 & 5 & 100.0\% \\
restheart & 117 & 400 & 42 & 0 & 0.0\% \\
Saturn & 100 & 323 & 175 & 28 & 16.0\% \\
seatunnel-web & 49 & 103 & 1 & 1 & 100.0\% \\
sofa-tracer & 191 & 406 & 120 & 19 & 15.8\% \\
spring-boot-realworld-example-app & 23 & 67 & 59 & 56 & 94.9\% \\
spring-boot-starter & 131 & 117 & 80 & 46 & 57.5\% \\
spring-boot-thin-launcher & 43 & 215 & 81 & 43 & 53.1\% \\
spring-cloud-code & 42 & 9 & 7 & 7 & 100.0\% \\
spring-cloud-contract & 138 & 383 & 54 & 16 & 29.6\% \\
spring-cloud-security & 12 & 9 & 4 & 1 & 25.0\% \\
spring-hateoas & 393 & 726 & 171 & 74 & 43.3\% \\
spring-security-registration & 16 & 43 & 43 & 43 & 100.0\% \\
spring-social & 100 & 207 & 54 & 30 & 55.6\% \\
springboot-guide & 17 & 21 & 14 & 13 & 92.9\% \\
swagger-core & 1,378 & 950 & 7 & 7 & 100.0\% \\
togglz & 245 & 495 & 169 & 19 & 11.2\% \\
usergrid & 545 & 1,538 & 151 & 55 & 36.4\% \\
webbit & 53 & 131 & 5 & 0 & 0.0\% \\
wrongsecrets & 97 & 263 & 122 & 68 & 55.7\% \\
yanagishima & 9 & 10 & 4 & 4 & 100.0\% \\
\midrule
\textbf{Total} & 15,169 & 26,566 & 3,233 & 1,373 & 42.5\% \\
\bottomrule
\end{tabular}%
}
\label{tb:integration-large}
\end{table}

% This RQ investigates how frequently developers write API-level tests that exercise both the service and persistence layers of a web API application. Such tests execute against persistent application state rather than only testing a controller or service in isolation. Their outcomes may therefore depend on state created before the test or left behind by previous executions, making state independence an important reliability requirement.
This RQ examines the prevalence of API-level integration tests that exercise the persistence layer and therefore require persistent-state independence.

We first evaluate whether \tool can reliably distinguish persistence-layer integration tests from other API tests. As shown in Table~\ref{tb:rq3_accuracy}, it achieves \textbf{99.7\% accuracy} for the \textit{Integration} label on the 12-application validation dataset. It reaches 100\% accuracy on 10 applications, with the remaining two errors consisting of a single misclassified test each in \textit{ocvn} and \textit{shopizer}. The approach also correctly identifies applications such as \textit{languagetool} and \textit{ofbiz}, which contain no persistence-layer integration tests, providing confidence in the labels produced for the larger dataset.

% Table~\ref{tb:integration} shows that integration tests are common in the validation dataset: 62.10\% of the API tests are integration tests. However, their prevalence varies substantially by application. All API tests in \textit{cwa-verification}, \textit{features-service}, \textit{gestaohospital}, and \textit{proxyprint} exercise the persistence layer, whereas \textit{languagetool} and \textit{ofbiz} contain none. Note that the \textit{Integration Tests} counts are based on the validated results, rather than \tool-generated labels. Because most validation applications originate from EMB, we use this dataset primarily to validate the labeling approach rather than to estimate real-world prevalence.
Table~\ref{tb:integration} shows that integration tests account for 63.6\% of API tests in the validation dataset, although their prevalence varies substantially across applications. All API tests in \textit{cwa-verification}, \textit{features-service}, \textit{gestaohospital}, and \textit{proxyprint} are integration tests, whereas \textit{languagetool} and \textit{ofbiz} contain none. Because most validation applications originate from EMB, we use this dataset primarily to validate the labeling approach rather than estimate real-world prevalence. The integration-test counts reported in Table~\ref{tb:integration} are based on the manually validated labels rather than \tool's predictions.

% The primary prevalence result comes from the full dataset in Table~\ref{tb:integration-large}. Of the 3,233 identified API tests, 1,373 (\textbf{42.47\%}) exercise both the service and persistence layers. Such tests appear in 45 of the 50 (\textbf{90\%}) applications, showing that the need for persistent-state independence is widespread. In 18 applications, every API test is an integration test, including \textit{COLA}, \textit{database-rider}, and \textit{spring-security-registration}. Conversely, five applications contain no identified persistence-layer integration tests, while projects such as \textit{iri}, \textit{jhipster-lite}, and \textit{togglz} contain only small proportions.

The primary prevalence results come from the full dataset (Table~\ref{tb:integration-large}). Of the 3,233 identified API tests, 1,373 (\textbf{42.5\%}) exercise both the service and persistence layers. These tests appear in 45 of the 50 (\textbf{90\%}) applications, indicating that persistent-state independence is a relevant concern. In 18 applications, every API test is an integration test, including \textit{COLA}, \textit{database-rider}, and \textit{spring-security-registration}. In contrast, five applications contain no persistence-layer integration tests, whereas projects such as \textit{iri}, \textit{jhipster-lite}, and \textit{togglz} contain only a small fraction.

% These results show that state independence is relevant to a substantial fraction of real-world API tests, but not to every API test. API-testing frameworks are also used for mocked, controller-level, and protocol-level tests that do not access persistent state. Techniques for improving state independence should therefore first identify whether a test crosses the service--persistence boundary.
Overall, these results show that state independence is relevant to a substantial proportion of real-world API tests. API-testing frameworks are also used for mocked, controller-level, and protocol-level tests that do not interact with persistent state. Consequently, techniques for improving state independence should first distinguish persistence-layer integration tests from other API tests.

\begin{findingbox}{1}
{
% Persistent-state independence is frequently necessary in API testing. In the full dataset, 42.47\% API tests are integration tests exercising both the service and persistence layers, and 90\% applications contain at least one such test. 
% Our approach identifies these tests with 99.71\% accuracy on the validation dataset, supporting confidence in the full-dataset results.
Persistent-state independence is frequently necessary in API testing. In the full dataset, 42.5\% of API tests exercise persistent state, and 90\% of applications contain at least one such test.
}
\end{findingbox}
\subsection{Prevalence of state independence}
\label{sec:rq2}

% We infer state independence of a test method by comparing whether it requires data load and cleanup with the presence of data load and cleanup. 

We determine a test’s state independence by comparing its required data setup and cleanup with the operations it actually performs.

In the validation dataset, 424 of the 436 API-level integration tests (97.3\%) are fully state independent. The remaining 12 tests are not state independent: nine belong to \textit{petclinic} and three to \textit{shopizer}. The nine \textit{petclinic} tests are all defined in \textit{ClinicServiceTests} and assume that the database has already been populated. Rather than establishing the required state themselves, they rely on a predefined SQL script configured through \textit{application.properties}. Because this dependency is external to the test class, it can be overlooked when the tests or configuration are modified, leading to failures or unexpected behavior. The three \textit{shopizer} tests belong to \textit{ShoppingCartAPIIntegrationTest}, which uses the \textit{@Order} annotation to enforce a fixed execution order. These tests depend on state created by earlier tests and therefore fail when executed in isolation. Such inter-test dependencies also increase maintenance effort by requiring developers to preserve the expected persistent state throughout the ordered test sequence.

% Out of 1,373 integration tests in the full dataset, \tool discovered 14 that are not state independent, while the remaining 1,359 integration tests~(98.98\%) are state independent. 
% Among the 14 non-state independent tests,  9 tests lack proper cleanup after execution and 5 tests have no data loading, depending on pre-existing data in the persistent state. 
% \textit{spring-boot-thin-launcher} contains 3 tests in a test class relying on data loading configured in an external file, similar to the cases in \textit{petclinic}; \textit{MyShopPlus} and \textit{ballcat} each also has one such test.
% \textit{usergrid} and \textit{hsweb-framework} contains 3 and 2 tests, respectively, that change the persistent state without cleanup after execution, so do \textit{ballcat}, \textit{COLA}, \textit{eventuate-tram-examples-customers-and-orders} and \textit{spring-security-registration}, each has one such case.

In the full dataset, \tool identifies 1,359 of the 1,373 API-level integration tests (98.98\%) as fully state independent. Of the remaining 14 tests, nine are partially state independent because they modify persistent state without performing the necessary cleanup, while five are not state independent because they rely on pre-existing data. The five tests that rely on pre-existing data exhibit dependencies similar to those observed in \textit{petclinic}. Three tests from \textit{spring-boot-thin-launcher} rely on data loading configured in an external file, while \textit{MyShopPlus} and \textit{ballcat} each contain one such test. Among the nine tests that omit required cleanup, three are from \textit{usergrid}, two are from \textit{hsweb-framework}, and one each is from \textit{ballcat}, \textit{COLA}, 
% \textit{eventuate-tram-examples-customers-and-orders}, 
\textit{eventuate-tram-examples}, 
and \textit{spring-security-registration}.

Overall, the results show that developers overwhelmingly make API-level integration tests fully state independent. The relatively few exceptions are not distributed randomly but tend to cluster within particular test classes or projects, suggesting that they arise from project-level testing conventions. In particular, externally configured data loading can hide a test's dependence on existing state, while omitted cleanup can allow one test to affect later tests. Although these patterns are uncommon, they reduce the ability to execute tests independently and increase the maintenance cost of the affected test suites.

% \textit{spring-boot-thin-launcher} has 3 tests in a test class relying on data loading configured in \textit{application.properties}, similar to those in \textit{petclinic};
% \textit{MyShopPlus}: data load configured in applicaion.yml
% \textit{ballcat}: update, no cleanup; getting data, configured in application-mini.yml
% \textit{usergrid} contains 3 tests that change the persistent state without cleanup after execution; 
% \textit{hsweb-framework} have 2 tests that create or update an item in the database without cleanup.
% \textit{spring-security-registration}; create an item, no cleanup
% \textit{COLA}; create an item, no cleanup
% \textit{eventuate-tram-examples-customers-and-orders}; add items, no cleanup

\begin{findingbox}{2}
{
% Our approach identifies these tests with 99.71\% accuracy on the validation dataset, supporting confidence in the full-dataset results.
% The majority~(98.98\%) of API-level integration tests written by developers that are fully state independent. Only a small fraction is partially or non-state independent. The common causes for non-state independence include decoupled data loading configuration and presumed execution orders of tests.
% Developers write 98.98\% of API-level integration tests as fully state independent. Only 1.02\% are partially state independent or not state independent. The main causes are data loading logic decoupled from the test and dependencies on state established by externally configured setup or earlier test executions.
Across the analyzed projects, the vast majority of API-level integration tests (98.98\%) are fully state independent. The few exceptions either omit required cleanup or rely on externally managed persistent state.
}
\end{findingbox}
\subsection{Patterns of state independence}
\label{sec:rq3}

% \begin{figure*}[t]
%     \centering

%     \begin{subfigure}[b]{0.24\textwidth}
%         \centering
%         \includegraphics[width=\textwidth]{figures/RQ3/data_load_location_stacked_by_application.png}
%         \caption{Subfigure 1}
%         \label{fig:sub1}
%     \end{subfigure}
%     \hfill
%     \begin{subfigure}[b]{0.24\textwidth}
%         \centering
%         \includegraphics[width=\textwidth]{figures/RQ3/data_load_mechanism_stacked_by_application.png}
%         \caption{Subfigure 2}
%         \label{fig:sub2}
%     \end{subfigure}
%     \hfill
%     \begin{subfigure}[b]{0.24\textwidth}
%         \centering
%         \includegraphics[width=\textwidth]{figures/RQ3/data_cleanup_location_stacked_by_application.png}
%         \caption{Subfigure 3}
%         \label{fig:sub3}
%     \end{subfigure}
%     \hfill
%     \begin{subfigure}[b]{0.24\textwidth}
%         \centering
%         \includegraphics[width=\textwidth]{figures/RQ3/data_cleanup_mechanism_stacked_by_application.png}
%         \caption{Subfigure 4}
%         \label{fig:sub4}
%     \end{subfigure}

%     \caption{Overall caption describing all four subfigures.}
%     \label{fig:RQ3_per_app}
% \end{figure*}

Our taxonomy characterizes state-independent tests along two dimensions: location and mechanism. The location captures where developers implement data setup and cleanup logic, whereas the mechanism describes how they establish, modify, or remove persistent state.

\subsubsection{Data-Manipulation Location}

We identified four locations where developers implement state independence.

% \noindent\textbf{Test Fixture Method}. Developers can define test fixtures using annotations provided by the test framework to implement data load and cleanup code as the setup and teardown step. These test fixtures will be invoked by the test framework before and after the test method, which guarantees that necessary data are prepared before the test and changes to the persistence state made by the test are cleared after it. For example, JUnit allows developers to create setup methods using \textit{@Before} (JUnit 4) or \textit{@BeforeEach} (Junit 5) annotations so that the annotated method will be called before each test method. In the setup method, developers typically reload the persistence state using object-relation mapping like Java Persistence API, overwriting the persistence from a file, or sending REST requests to create required resources. Figure~\ref{fig:rq3_fixture_example} shows such an example in OCVN: the setup method reloads the persistent state \textit{releaseRepository} from a local test file, and the teardown methods cleans all data after each test. The approach ensures the invocation of setup and teardown methods and reduces code redundancy as the fixture methods are applied to the entire test class. However, it lacks flexibility if different test methods actually require different data to be loaded and cleaned up, which is why in most cases the setup is reloading the whole persistence state and the teardown is deleting everything.

\textit{Test Fixture Method}. Developers commonly implement data setup and cleanup in test fixtures using framework-provided setup and teardown annotations. For example, JUnit invokes methods annotated with \ttsmall{@Before} (JUnit 4) or \ttsmall{@BeforeEach} (JUnit 5) before each test, allowing developers to initialize the required persistent state through mechanisms such as JPA, database restoration, or REST requests. Figure~\ref{fig:rq3_fixture_example} shows an example from OCVN, where the setup method reloads \textit{releaseRepository} from a local test file and the teardown method removes all persistent data after each test.
Because fixture methods are automatically executed for each test in the class, this approach reduces code duplication and guarantees consistent setup and cleanup. Its main limitation is reduced flexibility: when different tests require different state, developers often resort to reloading and clearing the entire database for each test.

\begin{figure}[t]
\centering
\begin{mintedjava}
@Before
public void setUp() throws Exception {
  releaseRepository.deleteAll();
  final ClassLoader classLoader=getClass().getClassLoader();
  final File file=new File(classLoader.getResource("json/endpoint-data-test.json").getFile());
  final JsonImportPackage releasePackageJsonImport=new ReleasePackageJsonImport(releaseRepository, file);
  releasePackageJsonImport.importObjects();
}
@After
public void tearDown() {
  releaseRepository.deleteAll();
}
\end{mintedjava}
\caption{Test fixture methods in OCVN.}
\label{fig:rq3_fixture_example}
\end{figure}

\begin{figure}[t]
    \centering
    \begin{mintedjava}
@Test
public void testContributorsGet_Serialization() ... {
  // given
  repository.deleteAll();
  Contributor c = newContributor().organizationName("IBM").save();
  // when
  String url = contributorUrl().queryParam("organizations", "IBM").toUriString();
  Map<String, Object>[] contributors = exchange(GET, url, Map[].class).getBody();
  // then
  assertEquals(contributors.length, 1);
  assertThat(contributors[0].get("id"), equalTo((int) c.getId()));
  assertThat(contributors[0].get("snapshotDate"), equalTo(c.getSnapshotDate().getTime()));
}
    \end{mintedjava}
    \caption{Test methods in catwatch.}
    \label{fig:rq3_test_method_example}
\end{figure}

% \noindent\textbf{Test Method}. To accommodate the need to have fine-grained data manipulation for different test methods, developers can place the data load logic at the beginning of each test method and the cleanup logic at the end of each test method. In this way, the setup and teardown can be customized for each test so that each test can have its specialized persistence state before executing and revert the exact changes it makes before exiting. Figure~\ref{fig:rq3_test_method_example} is an example test from catwatch. At the beginning of the test method, the persistence state is reset and a specific resource is created, which is used subsequently in the test. This approach offers a more precise control over the data; however, the setup and teardown are more coupled to the test method, leading to code redundancy and heavier maintenance cost. 

\textit{Test Method}. To provide test-specific setup and cleanup, developers can place data-manipulation logic directly within each test method. This allows each test to initialize only the required persistent state and clean up only the changes it introduces. Figure~\ref{fig:rq3_test_method_example} shows an example from \textit{catwatch}, where the test resets the persistent state and creates a specific resource before exercising the API.
Compared with fixture methods, this approach offers finer-grained control over persistent state but couples setup and cleanup logic to individual tests, increasing code duplication and maintenance effort. Moreover, cleanup may not happen in the event of a test failure or crash.
% \hl{another downside is that cleanup may not happen in case of test failures/crashed} 

% \noindent\textbf{Test Annotation}. Developers may find it handy to use some annotations provided by the test framework or the API framework to perform data load or data cleanup when the logic is simple and straightforward, i.e., executing some pre-defined SQL scripts to populate the database. Figure~\ref{fig:rq3_annotation_example} presents an example in Features-Service that uses Spring's \textit{@Sql} annotation to achieve state independence for the entire test class. With the annotation, the two SQL scripts will be executed against the underlying database, which clears all data and re-populates it with pre-defined data. Despite that this is a class annotation, Spring will execute these SQL scripts before every test method of the class, guaranteeing state independence across test methods. Additionally, Spring's \textit{@Transactional} annotation can produce a similar behavior: it places the execution of the annotation test method inside a transaction of the underlying persistent data. Spring will roll back this transaction after the test method finishes. Therefore, any changes to the persistent data will not affect the test database or leak into later tests.

\textit{Test Annotation}. Developers can use framework annotations to implement state independence declaratively. Figure~\ref{fig:rq3_annotation_example} shows a test class from \textit{Features-Service} that uses Spring's \ttsmall{@Sql} annotation to execute SQL scripts before each test, clearing and repopulating the database with predefined data. Although applied at the class level, the scripts are executed before every test method, ensuring state independence across the class. Spring's \ttsmall{@Transactional} annotation provides a similar mechanism by executing each test within a database transaction that is automatically rolled back on completion. As a result, any changes made during the test are discarded and cannot affect subsequent tests.

\begin{figure}[t]
\centering
\begin{mintedjava}
@RunWith(SpringJUnit4ClassRunner.class)
@SpringApplicationConfiguration(classes = Application.class)
@Sql({"/empty-db.sql", "/data-test.sql"})
@WebIntegrationTest
public class ProductsConstraintsIntegrationTests {
  @Test
  public void canAddRequiresConstraint() { ... }
  @Test
  public void canAddExcludesConstraint() { ... }
  ... }
\end{mintedjava}
\caption{Test annotations in features-service.}
\label{fig:rq3_annotation_example}
\end{figure}

% \noindent\textbf{Not Present}. This means there is no data load or cleanup code found for the test method. It can be that the test method itself neither relies on a specific persistent state, nor makes changes to it, which means the test method is state independent by its nature. It might also be the case that the test method lacks necessary data load or cleanup steps, resulting in a state dependence.

\textit{Not Present}. This category captures tests for which no data setup or cleanup logic is present. Such tests may be inherently state independent because they neither depend on nor modify persistent state. Alternatively, they may lack the setup or cleanup required for state independence.

\subsubsection{Data-Manipulation Mechanism}

We identified 10 data-manipulation mechanisms, together with two outcome labels “Not Needed” and “Not Present.”

\textit{Framework Annotation}. Developers implement data setup and cleanup declaratively through framework annotations, such as Spring’s \ttsmall{@Sql} and \ttsmall{@Transactional}, which automatically execute the associated behavior before or after each test, eliminating the need for explicit setup or teardown code.

\textit{Persistence Framework API}. Persistent state is manipulated through persistence framework APIs, such as Spring Data's \ttsmall{CrudRepository\hspace{0pt}.save()} and \ttsmall{CrudRepository\hspace{0pt}.delete()}, Jakarta Persistence's \ttsmall{EntityManager}, or containerized database APIs. This is the most direct way to create, modify, or remove application data from test code.

\textit{Database JDBC API}. Rather than using a persistence framework, developers manipulate persistent state directly by executing SQL through JDBC APIs, such as \ttsmall{PreparedStatement\hspace{0pt}.\hspace{0pt}execute()}. This provides low-level control over the database.

\textit{REST/HTTP API}. Data setup or cleanup is performed by sending HTTP requests to the application to create, modify, or delete resources. This exercises the same API surface used by clients while indirectly manipulating persistent state.

\textit{File System Resource API}. Persistent state is initialized from files using file-system APIs (e.g., \ttsmall{Files.readAllLines()}). Unlike framework annotations, the files are read directly rather than executed as scripts or processed by a persistence framework.

\textit{Mocking/Stubbing API}. Instead of modifying persistent state, developers use mocking or stubbing frameworks (e.g., Mockito) to emulate the required state within the test scope. Because the mocked behavior is local to the test, it leaves no persistent side effects. 
Tests using mocks can still be integration tests because they interact with multiple layers or components of the application and \textit{intend} to interact with persistence.

% \noindent\textit{Custom Protocol API}. Similar to the REST/HTTP pattern, this mechanism manipulates application state through a non-HTTP protocol, typically using a custom client library.

\textit{Process Management API}. Developers establish the required state by starting, stopping, or restarting external processes (e.g., using \ttsmall{ProcessBuilder}). This is commonly used when the application under test runs in a separate process and restarting it resets the persistent state.

\textit{In-Memory Server Setup}. Developers create and destroy an in-memory server or service instance that provides the required state during test execution. This pattern is common when testing isolated application components that can be instantiated independently.

\textit{Other Java API}. Data manipulation is encapsulated in application-specific helper methods whose behavior cannot be attributed to a single mechanism above. These helpers often combine multiple APIs or perform substantial processing before establishing the required state.

\textit{Does Not Fit Any Pattern}. This fallback category captures rare mechanisms that do not fit the current taxonomy. 
% \hl{After iterative taxonomy expansion and manual review, only 4 tests (0.9\%) in the validation dataset remained in this category while it's not used at all in the full dataset.}

\textit{Not Needed}. Data setup or cleanup is unnecessary because the test is inherently state independent.

\textit{Not Present}. Data setup or cleanup is required but absent, indicating state dependence.

\subsubsection{Experiment Results and Analysis}

\begin{table}[t]
    \centering
    \scriptsize
    \setlength{\tabcolsep}{2pt}
    \caption{Labeling accuracy of \tool.}
\resizebox{1\linewidth}{!}{
\begin{tabular}{lrrrrrrr}
\toprule
      & & \multicolumn{3}{c}{Data Load} & \multicolumn{3}{c}{Data Cleanup} \\
\cmidrule{3-5}
\cmidrule{6-8}
Application & Integration & Location & Mechanism & Required & Location & Mechanism & Required \\
\midrule
catwatch & 100.0\% & 96.5\% & 94.7\% & 96.5\% & 100.0\% & 100.0\% & 100.0\% \\
cwa-verification & 100.0\% & 92.5\% & 92.5\% & 92.5\% & 91.0\% & 100.0\% & 100.0\% \\
features-service & 100.0\% & 100.0\% & 100.0\% & 100.0\% & 100.0\% & 100.0\% & 100.0\% \\
genome-nexus & 100.0\% & 100.0\% & 100.0\% & 100.0\% & 100.0\% & 100.0\% & 100.0\% \\ 
gestaohospital & 100.0\% & 100.0\% & 100.0\% & 90.9\% & 100.0\% & 100.0\% & 100.0\% \\
languagetool & 100.0\% & 100.0\% & 100.0\% & 100.0\% & 100.0\% & 100.0\% & 100.0\% \\
market & 100.0\% & 91.3\% & 93.5\% & 97.8\% & 100.0\% & 100.0\% & 100.0\% \\
ocvn & 99.2\% & 99.2\% & 74.6\% & 99.2\% & 100.0\% & 100.0\% & 100.0\% \\
proxyprint & 100.0\% & 100.0\% & 87.5\% & 100.0\% & 75.0\% & 87.5\% & 100.0\% \\
\midrule
ofbiz & 100.0\% & 89.2\% & 95.4\% & 95.4\% & 96.9\% & 98.5\% & 98.5\% \\
petclinic & 100.0\% & 94.3\% & 94.3\% & 94.3\% & 98.1\% & 98.1\% & 98.1\% \\
shopizer & 98.2\% & 100.0\% & 96.4\% & 98.2\% & 100.0\% & 100.0\% & 100.0\% \\\midrule
% \hline
\textbf{Overall} & 99.71\% & 96.06\% & 91.98\% & 97.23\% & 98.40\% & 99.56\% & 99.71\% \\
\bottomrule
\end{tabular}
}
\label{tb:rq3_accuracy}
\end{table}

Table~\ref{tb:rq3_accuracy} reports the accuracy of \tool on the manually validated dataset. The approach achieves high accuracy across all labeling dimensions: 96.1\% for data-setup location, 92.0\% for data-setup mechanism, 97.2\% for whether data setup is required, 98.4\% for cleanup location, 99.6\% for cleanup mechanism, and 99.7\% for whether cleanup is required. These results demonstrate that \tool can reliably identify persistent-state management patterns.

Figure~\ref{fig:RQ3_location_overall_full} summarizes where developers implement data load and cleanup. 
No explicit data setup is present in 51.5\% of the 1,373 integration tests. When setup is implemented, it appears most often within the test method (25.9\%), followed by fixture methods (19.6\%) and annotations (3.1\%). Cleanup is even less common: 68.9\% of tests contain no explicit cleanup logic, while 25.3\% perform cleanup in fixture methods and only 4.0\% within the test method.

Figure~\ref{fig:RQ3_mechanism_overall_full} presents the distribution of data-manipulation mechanisms.
The mechanism distribution explains the large proportion of tests without explicit state manipulation. Data setup is unnecessary for 51.6\% of the tests, and cleanup for 69.4\%. Among tests requiring explicit setup, mocking/stubbing APIs are the most common mechanism (16.5\%), followed by persistence-framework APIs (11.1\%), application-specific helper APIs (7.3\%), and in-memory server setup (5.4\%). Cleanup mechanisms are more evenly distributed, with persistence-framework APIs accounting for 9.0\%, application-specific helper APIs for 7.9\%, and mocking/stubbing APIs for 6.7\%.

The results show that developers do not necessarily implement data setup and cleanup symmetrically. As shown in Figure~\ref{fig:RQ3_location_overall_full}, the dominant flow is from no setup to no cleanup, indicating that many integration tests neither require specific initial state nor leave persistent side effects. Among tests with explicit state manipulation, setup is frequently implemented within the test method (25.9\%), whereas cleanup rarely is (4.0\%). Instead, test-method setup most often flows to either fixture-based cleanup or no cleanup, while fixture-based setup is split between fixture-based cleanup and no cleanup. These patterns suggest that developers commonly customize setup for individual tests while centralizing reusable cleanup in fixtures.

% The mechanism flows in Figure~\ref{fig:RQ3_mechanism_overall_full} reveal the same design choices. Mocking/stubbing commonly flows to no cleanup because its effects are scoped to the test execution.  Persistence framework API loading has dispersed cleanup paths, but it's frequently paired with persistence framework API cleanup because it modifies the actual persistent state. Framework annotations tend to be paired across loading and cleanup, such as SQL-based initialization followed by transactional rollback. 
% Application-specific Java APIs and in-memory server setup have more dispersed cleanup paths, reflecting project-specific abstractions for resetting state.

The mechanism flows in Figure~\ref{fig:RQ3_mechanism_overall_full} reveal similar design choices. Mocking/stubbing almost always flows to no cleanup because its effects are confined to the test scope. Persistence-framework APIs exhibit more diverse cleanup paths but are frequently paired with persistence-framework cleanup because they modify real persistent state. Framework annotations also tend to be used symmetrically, such as SQL-based initialization followed by transactional rollback.

% The results identify four common practices for creating state-independent tests. First, many tests require neither explicit loading nor cleanup because they do not depend on, or modify, relevant persistent state.  Second, developers use a fixture-managed lifecycle, in which setup and teardown methods prepare and reset shared state around each test. Third, developers use test-specific loading with centralized cleanup: data is created inside the test method, while cleanup is handled by a reusable fixture or is unnecessary. Fourth, developers rely on self-contained isolation mechanisms, particularly mocking or stubbing and framework annotations, whose effects are automatically scoped or rolled back.

Overall, the results reveal four common practices for achieving state independence. First, many tests require neither explicit setup nor cleanup because they neither depend on nor modify persistent state. Second, developers adopt a fixture-managed lifecycle, with setup and teardown methods preparing and resetting shared state. Third, developers perform test-specific setup while centralizing cleanup in reusable fixtures or omitting it when unnecessary. Finally, developers rely on self-contained isolation mechanisms, particularly mocking/stubbing and framework annotations, whose effects are automatically scoped or rolled back.

% Among explicit mechanisms, persistence-framework APIs and mocking or stubbing are the most common. Persistence APIs support direct creation and removal of real application data, whereas mocks avoid persistent side effects altogether. Overall, data loading is more frequent and more test-specific than cleanup; cleanup is usually unnecessary, automatically managed, or centralized in test fixtures.

Among explicit mechanisms, persistence-framework APIs and mocking/stubbing are the most prevalent. Persistence APIs directly manipulate application data, whereas mocking avoids persistent side effects altogether. Overall, data setup is more common and more test-specific than cleanup, which is often unnecessary, automatically managed, or centralized in fixtures.

% The results reveal that there is no single dominant strategy for implementing state independence across web API integration tests. Developers combine test fixtures, test-method-local logic, and annotations with a wide range of persistence, mocking, file-system, REST, and application-specific APIs. However, two broad tendencies emerge. First, explicit data loading is more common and more diverse than explicit cleanup. Second, loading is often customized for individual tests, whereas cleanup, when required, is more frequently centralized in reusable fixture methods.

\begin{findingbox}{3}
{
% Developers commonly create state-independent tests through fixture-managed setup and teardown, test-specific loading combined with centralized or unnecessary cleanup, framework-managed initialization and rollback, and scoped mocking or stubbing. 
% The load-to-cleanup flows show that loading and cleanup are often asymmetric: developers customize state preparation for individual tests but avoid or centralize cleanup whenever possible.
% Developers implement state independence using heterogeneous and application-specific combinations of locations and mechanisms. Data loading is commonly performed within test or fixture methods using mocking and persistence APIs, while cleanup is less frequently required and is typically centralized in fixture methods. 
% The diversity of these practices motivates an extensible labeling taxonomy rather than a technique based on a single predefined state-management pattern.
Developers achieve state independence through diverse combinations of locations and mechanisms. Setup typically occurs in test or fixture methods via persistence or mocking APIs, whereas cleanup is less often needed and is usually centralized in fixtures or handled automatically.
% Across the analyzed projects, developers implement state independence using diverse combinations of locations and mechanisms. Data setup is commonly performed in test or fixture methods using persistence or mocking APIs, whereas cleanup is less frequently required and is typically centralized in fixture methods or handled automatically.
}
\end{findingbox}

\begin{figure}[t]
    \centering
    \subfloat[]{%
        \label{fig:RQ3_location_overall_full}
        \includegraphics[width=\linewidth]{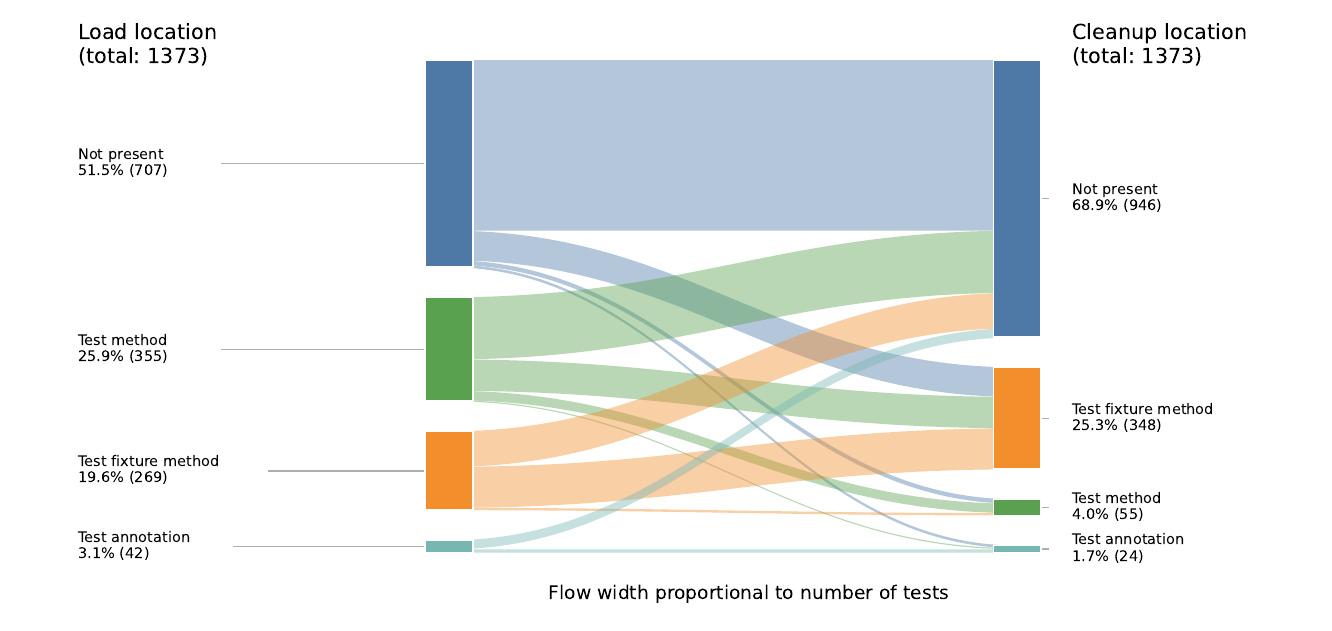}
    }
    \vspace{0.1em}
    \subfloat[]{%
        \label{fig:RQ3_mechanism_overall_full}
        \includegraphics[width=\linewidth]{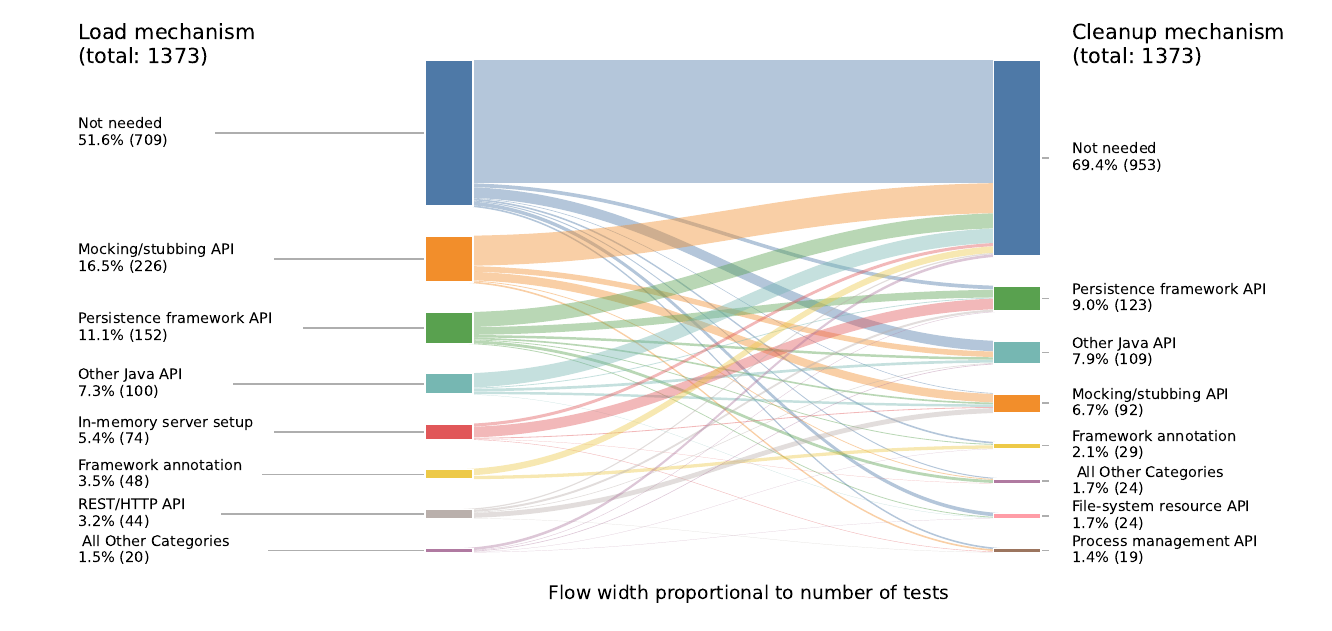}
    }
    \caption{Distribution of load-to-cleanup pattern flows in the full dataset: (a) data-manipulation location, (b) data-manipulation mechanism.}
    \label{fig:RQ3_overall_full}
\end{figure}

\subsection{State independence in agent-generated tests}
\label{sec:rq4}

% \begin{figure}[t]
%     \centering
%     \includegraphics[width=\linewidth]{figures/RQ4/location_load_to_cleanup_alluvial.png}
%     \caption{Agent-generated tests: distribution of data-manipulation location and load-to-cleanup pattern flows.}
%     \label{fig:RQ4_location}
% \end{figure}

% \begin{figure}[t]
%     \centering
%     \includegraphics[width=\linewidth]{figures/RQ4/mechanism_load_to_cleanup_alluvial.png}
%     \caption{Agent-generated tests: distribution of data-manipulation mechanism and load-to-cleanup pattern flows}
%     \label{fig:RQ4_mechanism}
% \end{figure}

\begin{figure}[t]
    \centering
    \subfloat[]{%
        \label{fig:RQ4_location}
        \includegraphics[width=\linewidth]{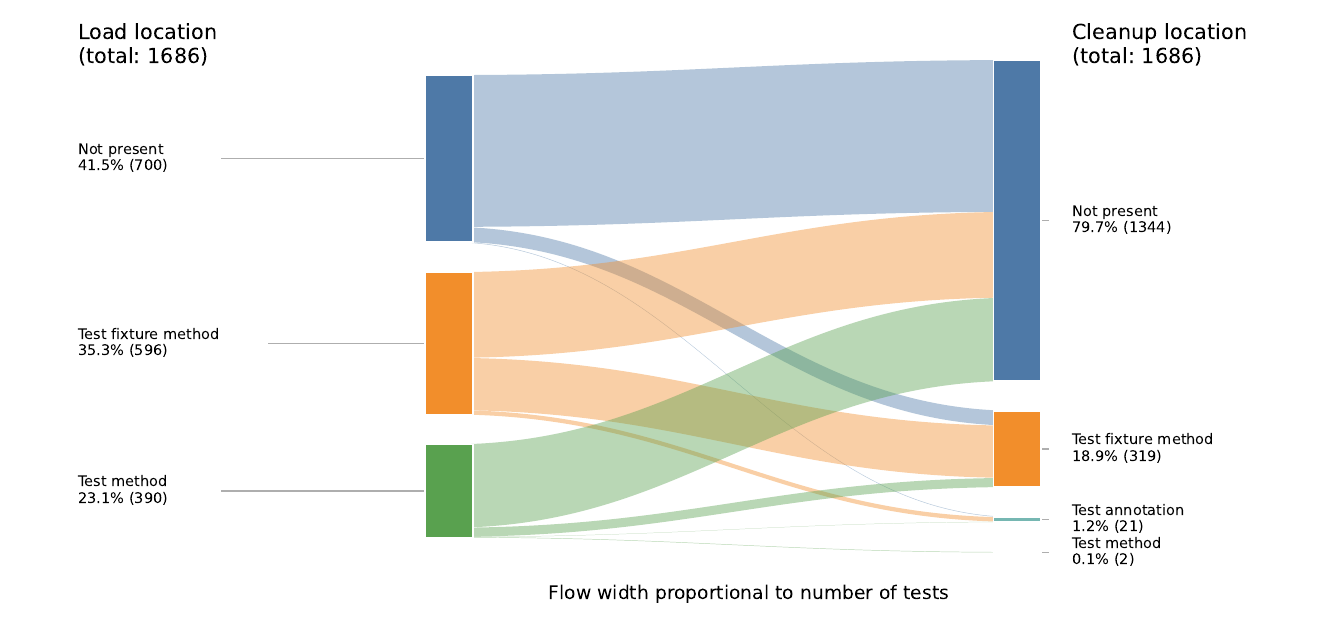}
    }
    \vspace{0.1em}
    \subfloat[]{%
        \label{fig:RQ4_mechanism}
        \includegraphics[width=\linewidth]{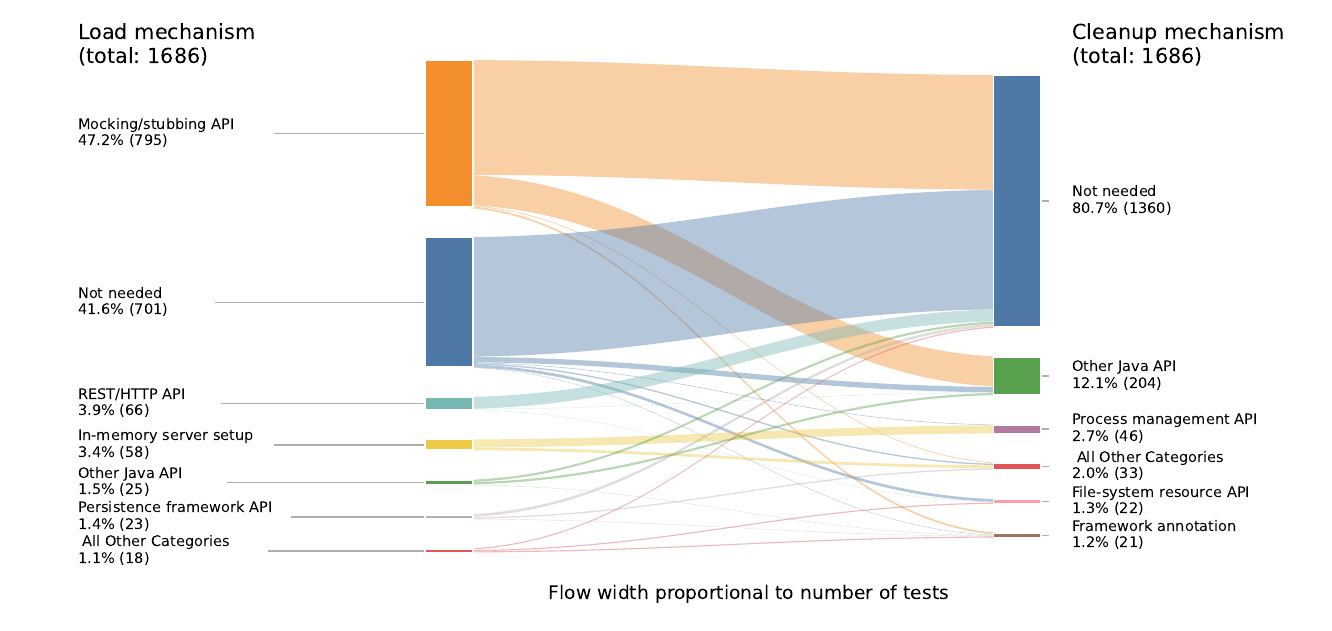}
    }
    \caption{Distribution of load-to-cleanup pattern flows in agent-generated tests: (a) data-manipulation location, (b) data-manipulation mechanism.}
    \label{fig:RQ4_overall}
\end{figure}

To investigate how state-of-the-art coding agents manage persistent state, we generated a new API test suite for each application in the full dataset using Claude Code. For each application, we removed the original test suite and instructed the agent to inspect the repository, identify all exposed HTTP endpoints, and generate HTTP-based API tests using the frameworks and dispatch mechanisms already available in the project. The agent iteratively executed and repaired the generated tests until the suite compiled and passed, removing tests that could not be made reliable. We then applied \tool to the resulting 1,686 agent-generated integration tests. Figure~\ref{fig:RQ4_overall} summarizes the observed state-management patterns.

% As shown in Figure~\ref{fig:RQ4_location}, 41.6\% of the generated tests contain no explicit data-loading logic. When loading is present, it is most commonly implemented in fixture methods (36.7\%), followed by test methods (21.8\%). Cleanup is substantially less common: 78.0\% of the tests contain no explicit cleanup, 20.6\% perform cleanup in fixture methods, and 1.4\% use test annotations. Cleanup is rarely (0.1\%) implemented directly in the test method.

Figure~\ref{fig:RQ4_overall}(a) shows that 41.5\% of the generated tests require no explicit data setup. When setup is needed, it is most commonly performed in fixture methods (35.3\%), followed by test methods (23.1\%). Cleanup is even less common: 79.7\% of the tests contain no explicit cleanup, while the remainder primarily perform cleanup in fixtures (18.9\%); generated tests rarely perform cleanup directly in the test method. The dominant load-to-cleanup flows are tests requiring neither setup nor cleanup, fixture-based setup followed by either fixture cleanup or no cleanup, and test-local setup without cleanup. Compared with developer-written tests, the agent relies much more heavily on shared fixtures, making fixture methods the dominant location for setup rather than test methods.

Figure~\ref{fig:RQ4_overall}(b) shows an even stronger concentration in the mechanisms used to establish persistent state. Nearly half of the generated tests rely on mocking or stubbing (47.2\%), while another 41.6\% require no setup. Only 3.9\% establish state through REST/HTTP APIs, and fewer than 3.5\% use in-memory server setup or other mechanisms. Cleanup is similarly sparse: 80.7\% of the tests require none, while the remainder primarily rely on application-specific helpers (12.1\%), followed by process management (2.7\%) and file-system resource (1.3\%). The mechanism flows show that mock-based setup infrequently requires cleanup, whereas application-specific setup and cleanup are occasionally paired.

Compared with developer-written tests, the generated suites rely on a much narrower range of state-management strategies. Whereas developers frequently establish persistent state through persistence framework APIs, application-specific helpers, in-memory servers, annotations, and other mechanisms, the agent overwhelmingly favors mocking and rarely establishes state through public APIs. 
% This strategy promotes state independence and minimizes cleanup, but it may also reduce integration depth by validating controller or service behavior without exercising real service–persistence interactions. These findings suggest that coding agents should optimize not only for independent execution, but also for realistic persistence-layer integration by discouraging unnecessary mocking and encouraging state establishment through public APIs or real persistence abstractions. Generated suites should therefore be evaluated not only for successful and independent execution, but also for whether they exercise the intended architectural layers.

\begin{findingbox}{4}
{
% The coding agent creates state-independent tests primarily through mocking or stubbing implemented within test fixture methods. Nearly half of the generated tests use mocks to establish state, while cleanup is unnecessary for 87.1\% of tests and is otherwise centralized in fixtures through application-specific helpers or annotations. Compared with developer-written tests, the generated suites employ a narrower and more mock-centric set of patterns, improving isolation but potentially limiting coverage of real service--persistence interactions.
The coding agent achieves state independence mainly through mocking. 47.2\% of generated tests establish state with mocks, and 80.7\% need no cleanup. Setup most often occurs in fixture methods, and the few tests that need cleanup also rely on them. Compared with developer-written tests, the generated tests follow a more mock-centric strategy.
% that improves isolation but may reduce coverage of real service--persistence interactions.
% The coding agent achieves state independence primarily through mocking or stubbing, typically centralized in shared fixture methods. Nearly half of the generated tests establish state using mocks, while 80.7\% require no cleanup; when cleanup is needed, it is typically delegated to shared helpers. Compared with developer-written tests, the generated suites adopt a narrower, more mock-centric strategy, improving isolation but potentially reducing coverage of real service--persistence interactions.
}
\end{findingbox}

\subsection{Quality of agent-generated tests}
\label{sec:rq5}

To further investigate how the coding agent’s preference for mocking and stubbing affects the quality of its generated tests, we measured the code coverage of agent-generated and developer-written tests and compared the results.
To better isolate the effect of mocking and stubbing, we additionally generated API integration tests with the coding agent using a new prompt, in which we instructed it to refrain from using mocking unless unavoidable, and aim to exercise real persistence.
For comparisons, we excluded the five applications without API integration tests (see Table~\ref{tb:integration-large}). Because the coding agent was instructed to generate only API integration tests, not unit tests, we ran only the integration tests recognized by \tool in each application for a fair comparison. To do so, we removed the test annotations from all other tests so that the test framework would neither discover nor run them.
We then deployed each application, attached JaCoCo to measure code coverage, and ran its tests. Not every application could be deployed or tested after the non-integration tests were removed, for various reasons: some require external dependencies to run, some fail to compile because build-time validation checks reject the modified code base, some are configured to skip integration tests, and some have build processes too complex for JaCoCo to attach to. Despite our efforts to configure these applications without modifying their code, we could not run the tests or collect reliable coverage for 15 of them.
% Then we tried to deploy these applications, use JaCoCo to monitor the code coverage, and run their tests. However, not all applications can be successfully deployed or have their tests run after the removal of non-integration tests: some applications require external dependency for running; some applications fail to compile due to validation check rejecting modified code base; some are configured to intentionally skip integration tests; and some have complicated build process, difficult for JaCoCo attachment. We did our due diligence in configuring them to run tests properly without modifying code base, but there are still several applications we could not run tests and collect code coverage correctly. 
After these exclusions, 30 applications remained for which we are confident the tests run and JaCoCo records coverage correctly. Table~\ref{tab:30apps} reports the line and method coverage of developer-written (\textit{dev}) and two sets of agent-generated tests (\textit{agent} and \textit{agent-new}) for these applications. 
Because JaCoCo reads compiled class files, and some build tools compile only the classes the tests use, a single JaCoCo report may cover only part of the source code. To account for this, we computed each application’s coverage against the union of the source lines visible in the three JaCoCo reports (developer-written and two agent-generated).
% Excluding those cases, we have 30 applications of which, we are confident that, tests can run and JaCoCo can record correct code coverage. Table~\ref{tab:30apps} presents the line coverage and method coverage percentage of developer-written tests and agent-generated tests of these 30 applications. Build tools might only compile classes that are used by the tests to accelerate building, and this can lead to JaCoCo only recording part of the source code as JaCoCo reads from the compiled class files. To address this, when computing coverage percentage for each application, we used the union of visible source lines in two JaCoCo records as the denominator.

As Table~\ref{tab:30apps} shows, compared to \textit{agent}, \textit{dev} achieved higher line coverage in 19 of the 30 applications and higher method coverage in 18 of them. On average (pooled mean), \textit{dev} reached 16.46\% line coverage and 16.09\% method coverage, compared with 7.74\% and 8.89\% for \textit{agent}. This gap suggests that the coding agent’s preference for mocking and stubbing limits how many components and layers of the application its tests exercise, lowering the quality of the resulting test suite.
Comparing \textit{agent} and \textit{agent-new}, we observed that by discouraging mocking we achieved higher line and method coverage in 20 of the 30 applications, resulting in an over 24\% relative increase in average line coverage and average method coverage. This increase further indicates that mocking has the limitation of exercising a smaller range of code base.
% As shown in Table~\ref{tab:30apps}, developer-written tests achieved better line coverage and method coverage in 19 and 18 applications, respectively. On application-wise average, developer-written tests achieved 16.46\% line coverage and 16.09\% method coverage, while agent-generated tests underperformed at 7.74\% line coverage and 8.89\% method coverage. This difference in code coverage between two kinds of tests suggests that the coding agent's preference to mocking/stubbing limits its ability to exercise different components and layers of the application, effectively impacting the test suite quality.

We next examined which lines and methods are covered exclusively by developer-written tests, exclusively by agent-generated tests, or by both. 
The top part of Table~\ref{tab:persistence-ralted_comp} compares \textit{dev} and \textit{agent}:
developer-written tests exclusively cover more lines (35,831 versus 4,783) and more methods (7,941 versus 1,612) than agent-generated tests. To estimate how much of this coverage involves persistence, we classified a line or method as persistence-related if its text contains a persistence-related name such as \ttsmall{jdbc}, \ttsmall{EntityManager}, or \ttsmall{SqlSession}. Developer-written tests exclusively cover 1,686 persistence-related lines and 504 persistence-related methods, whereas agent-generated tests exclusively cover only 209 and 137. The coverage gap therefore translates into a substantially weaker ability to exercise persistence code, consistent with the coding agent’s reliance on mocking reducing its interactions with real persistence.
% We further investigated what is exclusively covered by developer-written tests and agent-generated tests, and what is covered by both. Table~\ref{tab:persistence-ralted_comp} summarizes the number of lines and methods that are exclusive to either test suite and common in both. Developer-written tests have more exclusively covered lines than agent-generated tests do (35,831 versus 22,800), similarly for exclusively covered methods (7,941 versus 6,198). We also inspected how many covered lines and methods involve persistence-related operations. To estimate those numbers, we analyzed the text of each line and method by checking whether it contains persistence-related names such as \ttsmall{jdbc}, \ttsmall{EntityManager}, and \ttsmall{SqlSession}. We classify a line or method as persistence-related if it contains any of these names. As in Table~\ref{tab:persistence-ralted_comp}, developer-written tests exclusively covered 1,686 and 504 persistence-related lines and methods, respectively, while agent-generated tests exclusively covered only 209 and 137, respectively. These findings suggest that the difference in code coverage between two kinds of tests indeed translates to different ability in exercising persistence. Therefore, the coding agent's tendency in using mocking leads to fewer interactions with real persistence.

The bottom part of Table~\ref{tab:persistence-ralted_comp} presents comparison between \textit{dev} and \textit{agent-new}. \textit{agent-new} covers more lines and methods that are covered by \textit{dev}, and exclusively covers much more lines and methods than \textit{agent}. Moreover, \textit{agent-new} exclusively covers 1,037 persistence-related lines and 425 persistence-related methods, a significant improvement over \textit{agent}. Aligning with the increase in code coverage, this improvement in covering persistence suggests coding agent can generate better tests when guided not to rely on mocking.

\begin{findingbox}{5}
{
% The coding agent creates state-independent tests primarily through mocking or stubbing implemented within test fixture methods. Nearly half of the generated tests use mocks to establish state, while cleanup is unnecessary for 87.1\% of tests and is otherwise centralized in fixtures through application-specific helpers or annotations. Compared with developer-written tests, the generated suites employ a narrower and more mock-centric set of patterns, improving isolation but potentially limiting coverage of real service--persistence interactions.
% The coding agent achieves state independence primarily through mocking or stubbing, typically centralized in shared fixture methods. Nearly half of the generated tests establish state using mocks, while 80.7\% require no cleanup; when cleanup is needed, it is typically delegated to shared helpers. Compared with developer-written tests, the generated suites adopt a narrower, more mock-centric strategy, improving isolation but potentially reducing coverage of real service--persistence interactions.
The coding agent’s reliance on mocking for state independence is associated with lower test quality: its tests reach about half the line coverage of developer-written tests (7.74\% vs.\ 16.46\%) and cover far fewer persistence-related lines (209 vs.\ 1,686).
% The coding agent's preference to using mocking/stubbing for implementing state indenpendence in API integration tests results in worse quality of agent-generated tests. Comparing to developer-written tests, we observed lower code coverage and weaker ability to test real persistence on agent-generated tests.
We can improve the quality of generated tests by reducing the agent's reliance on mocking.
}
\end{findingbox}

\begin{table}[t]
\centering
\scriptsize
\caption{Comparison of code coverage of three test suites}
\label{tab:30apps}
\resizebox{1\linewidth}{!}{%
\begin{tabular}{lrrr|rrr}
\toprule
\multirow{2}{*}{Application} & \multicolumn{3}{l}{Line Coverage (\%)} & \multicolumn{3}{l}{Method Coverage (\%)} \\
 & \multicolumn{1}{l}{dev} & \multicolumn{1}{l}{agent} & \multicolumn{1}{l}{agent-new} & \multicolumn{1}{l}{dev} & \multicolumn{1}{l}{agent} & \multicolumn{1}{l}{agent-new} \\
\midrule
all-things-cqrs & 72.17 & 75.05 & 52.02 & 60.71 & 60.99 & 46.43 \\
ballcat & 12.72 & 2.79 & 4.60 & 11.48 & 2.96 & 4.54 \\
chaos-monkey-spring-boot & 72.42 & 36.05 & 39.27 & 71.96 & 37.57 & 40.74 \\
eventuate-tram-examples & 24.23 & 49.39 & 52.15 & 27.98 & 58.93 & 60.71 \\
eventuate-tram-sagas-examples & 14.29 & 64.61 & 75.32 & 15.95 & 64.42 & 74.85 \\
excel-spring-boot-starter & 54.99 & 56.76 & 61.20 & 64.17 & 65.00 & 65.83 \\
fastjson2 & 17.17 & 6.74 & 7.07 & 15.52 & 5.68 & 6.30 \\
getting-started-guides & 60.00 & 60.00 & 60.00 & 75.00 & 75.00 & 75.00 \\
gitlab-plugin & 34.69 & 16.61 & 21.75 & 38.51 & 21.70 & 28.80 \\
gs-rest-service & 71.43 & 71.43 & 71.43 & 80.00 & 80.00 & 80.00 \\
iri & 13.04 & 9.40 & 10.68 & 13.04 & 10.14 & 11.64 \\
jhipster-lite & 91.30 & 39.55 & 39.95 & 88.07 & 48.05 & 48.58 \\
jifa & 4.70 & 3.69 & 19.19 & 5.43 & 3.86 & 17.55 \\
keycloak-quickstarts & 20.27 & 11.04 & 4.05 & 17.60 & 19.20 & 8.00 \\
mapstruct-examples & 11.70 & 3.64 & 3.64 & 8.51 & 3.19 & 3.19 \\
problem-spring-web & 72.11 & 39.70 & 37.44 & 71.82 & 41.44 & 39.78 \\
redisson & 3.70 & 0.05 & 0.11 & 3.72 & 0.05 & 0.11 \\
seatunnel-web & 8.81 & 6.04 & 34.02 & 6.87 & 9.18 & 29.73 \\
spring-boot-realworld-example-app & 52.36 & 52.87 & 50.47 & 66.87 & 65.48 & 63.89 \\
spring-boot-starter & 90.88 & 24.78 & 27.02 & 93.13 & 19.24 & 21.99 \\
spring-boot-thin-launcher & 37.79 & 8.44 & 8.36 & 45.69 & 18.63 & 18.63 \\
spring-cloud-contract & 7.27 & 0.37 & 0.44 & 6.72 & 0.29 & 0.31 \\
spring-hateoas & 52.40 & 30.44 & 31.61 & 51.35 & 26.45 & 28.08 \\
spring-security-registration & 41.22 & 42.99 & 51.55 & 46.52 & 51.30 & 58.48 \\
spring-social & 20.51 & 12.41 & 19.87 & 22.52 & 11.14 & 21.16 \\
springboot-guide & 18.28 & 22.99 & 9.70 & 19.33 & 12.18 & 11.34 \\
swagger-core & 41.65 & 23.60 & 22.46 & 43.25 & 24.98 & 24.34 \\
togglz & 12.95 & 22.40 & 23.90 & 15.08 & 27.04 & 27.99 \\
wrongsecrets & 44.08 & 46.23 & 46.78 & 63.97 & 64.81 & 65.49 \\
yanagishima & 7.67 & 36.60 & 43.29 & 18.80 & 51.41 & 63.39 \\
\midrule
Average & 16.46 & 7.74 & 9.62 & 16.09 & 8.89 & 11.16 \\
\bottomrule
\end{tabular}%
}
\end{table}

\begin{table}[t]
\centering
\scriptsize
\caption{Pairwise comparison of persistence-related lines and methods covered by three test suites}
\label{tab:persistence-ralted_comp}
\resizebox{0.8\linewidth}{!}{%
\begin{tabular}{lrrrr}
\toprule
  & 
 \multicolumn{1}{l}{Lines} & \multicolumn{1}{l}{Methods} & \multicolumn{1}{l}{Persistence Lines} & \multicolumn{1}{l}{Persistence Methods} \\
 \midrule
dev exclusive  & 35,831 & 7,941 & 1,686 & 504 \\
agent exclusive  & 4,783 & 1,612 & 209 & 137 \\
common & 22,800 & 6,198 & 792 & 295 \\
\midrule
dev exclusive & 33,993 & 7,358 & 1,648 & 457 \\
agent-new exclusive & 9,640 & 3,029 & 1,037 & 425 \\
common & 24,638 & 6,781 & 830 & 342 \\
\bottomrule
\end{tabular}%
}
\end{table}
\section{Discussion}
\label{sec:discussion}

State independence and integration depth are distinct objectives. Tests can achieve independence by managing real persistent state or replacing persistence dependencies with mocks, but these strategies provide different assurance. The evaluated coding agent relied more heavily on mocking than developers, and its original suites exercised less application and persistence code. Explicitly discouraging unnecessary mocking increased pooled line coverage from 7.74\% to 9.62\%, suggesting benefits from explicit integration goals. When persistence integration is intended, generators should favor setup through public APIs or concrete persistence abstractions. 
Mocks remain appropriate for intentionally isolated controller or service tests.

Setup and cleanup require separate reasoning. The asymmetric load-to-cleanup flows reflect different obligations: setup establishes required preconditions, whereas cleanup prevents residual state from affecting other executions. 
% A resource-creation test may require cleanup without preloaded data. Conversely, a read-only operation may require initial data without additional cleanup if the fixture already contains or resets that state. 
Generators should therefore consider persistent effects across the complete lifecycle, including setup itself, rather than mechanically pairing setup and teardown. This reasoning requires context from fixtures, annotations, helpers, and configuration, beyond the test method alone.

% Evaluation should verify both independence and the intended interactions. Successful execution does not establish that a generated suite is independent or exercises real persistence. Tests should be checked individually, in different orders, repeatedly against the same environment, and in parallel when intended. These checks can expose hidden preconditions, accumulated state, and interference between tests. Generation and repair should also preserve the intended testing boundary when resolving failures. Our coverage results support explicitly targeting persistence integration, but further experiments with additional agents and generation runs, together with fault-detection studies, are needed to establish broader benefits.
\section{Related Work}
\label{sec:related}
Handling data dependence is a crucial challenge to automatic test generation for APIs since high-quality test suites should ideally be independent. 
Extensive work has been conducted in addressing this challenge~\cite{restler, forest, morest, LT-MOSA, arcuri2021, TOSEM20, SQL2021}. 
However, this is still regarded by researchers as an open problem, which requires improvements in techniques~\cite{REST_survey, Soo2022}. 
Prior approaches for tackling data dependence can be categorized into two kinds: handling resource dependence and handling database dependence.

\textbf{Resource dependence:}
API operations often depend on data produced by other operations, requiring tests to invoke endpoints in a valid order. Existing techniques infer these producer--consumer relationships from API specifications using graph-based models, such as the Operation Dependency Graph in RestTestGen~\cite{resttestgen}, the dynamically updated RESTful-service Property Graph in Morest~\cite{morest}, RESTler's dependency inference and sequence extension~\cite{restler}, and foREST's endpoint tree~\cite{forest}. Other approaches discover implicit dependencies dynamically from executions, including ARAT-RL~\cite{arat-rl} and DeepREST~\cite{deeprest}, while KAT~\cite{KAT} uses an LLM to extract endpoint dependencies from specifications.

\textbf{Database dependence:} 
% It is common for APIs to interact with databases and the execution might depend on the data in the database. EvoMaster is the first API testing technique to integrate SQL data generation to produce self-contained test cases~\cite{GECCO19, TOSEM20}. As a white-box technique, it intercepts SQL commands and applies heuristics to analyze them in order to guide its search-based test generation. During testing, it searches for SQL commands that, once executed, would set the database to a state satisfying the queries executed by each endpoint. Once found, it will record these SQL commands and will use a domain specific language to perform these commands before each unit tests when generating a test suite. To further ensure that the test cases are self-contained, its controller will reset the database to an initial state before populating it. A later update of 
% EvoMaster~\cite{SQL2021} introduced an algorithm to analyze the database dependency across different resources, e.g., two resources access the same table. With this algorithm, EvoMaster can leverage an existing database state, which was manipulated by some previously tested endpoints, to test other endpoints. EvoMaster thereby achieved better code coverage and fault detection with its generated tests.
API behavior often depends on database state. EvoMaster was the first API-testing technique to generate SQL setup code for state-independent tests~\cite{GECCO19, TOSEM20}. As a white-box approach, it intercepts and analyzes SQL queries to guide search-based generation toward database states that satisfy endpoint requirements. The resulting tests reset the database and execute the generated SQL setup before each test in test fixtures to ensure state independence. A later extension~\cite{SQL2021} analyzes dependencies between resources that access shared tables, allowing EvoMaster to reuse database state created through previously exercised endpoints and thereby improve code coverage and fault detection.
\section{Threats to Validity}
\label{sec:threat}

Our study has several limitations. 
First, we define state independence with respect to persistent application state and do not consider dependencies involving configurations, caches, external services, time, concurrency, or shared memory. 
\tool identifies candidate API tests through imported packages and JUnit annotations and infers state-management behavior from statically recoverable code context; it may therefore miss tests using unsupported libraries or dependencies hidden in external configuration, reflection, or runtime behavior. 
Although two independent labelers, an adjudicator, retrieval of prior cases, and manual validation improve reliability, the full dataset is not manually labeled, and the reported results remain subject to classification errors and LLM nondeterminism. 
The validation dataset also contributes to the initial taxonomy, which may make accuracy estimates optimistic for substantially different projects. 
External validity is limited by our focus on open-source Java web APIs, the exclusion of applications with more than 200 API tests from the full dataset, and the use of repository snapshots at a single point in time. 
Additionally, the coding agent study evaluates only one Claude Code configuration per application. 
% Its results should therefore be interpreted as a characterization of that setting rather than of coding agents in general. 
Future replications should include additional languages, industrial systems, larger projects, multiple agents and prompts, repeated generation runs, and dynamic validation under reordered, repeated, and parallel executions.
Our coverage evaluation in RQ5 excluded 15 of the 45 applications with integration tests due to external dependencies, build failures, or configurations incompatible with JaCoCo, which may bias coverage results toward more self-contained projects. Finally, because some build tools compile only referenced classes, normalizing coverage against the union of lines visible across the three JaCoCo reports and identifying persistence code via name matching are approximations of true coverage.
% \hl{discuss code coverage collection issues;}
% \hl{discuss deploying and running apps;}
\section{Conclusion and Future Work}
\label{sec:conclusion}

We presented an empirical study of persistent-state independence in web API testing across 62 open-source Java applications, supported by \tool, a human-in-the-loop, LLM-assisted labeling approach. In the 50-application full dataset, 42.5\% of API tests are integration tests that intend to exercise both the service and persistence layers. Developers achieve independence through diverse combinations of test-specific setup, fixtures, and declarative state management, with setup and cleanup often implemented in different patterns.
The evaluated coding agent adopted a narrower strategy, relying more heavily on mocking and stubbing. In the 30 runnable applications, its original suites achieved 7.74\% line coverage, compared with 16.46\% for developer-written suites. Explicitly discouraging unnecessary mocking and requesting real persistence increased generated line coverage to 9.62\% and method coverage from 8.89\% to 11.16\%, while also expanding persistence-related coverage. These results indicate that persistence integration should be an explicit generation objective alongside state independence.

The study provides a taxonomy and empirical foundation for generators that reason separately about required initial state, persistent side effects, and the interactions under test. Future work includes validating independence under isolated, reordered, repeated, and parallel execution; evaluating additional agents, prompts, and generation runs; and investigating whether the observed coverage gains improve fault detection. These extensions would help translate the identified practices into generators that produce independently executable tests with meaningful persistence integration.
% \IEEEtriggeratref{17}
\bibliographystyle{IEEEtran}
\bibliography{references}

\end{document}